\documentclass[reprint, aps, prb, amsmath, amssymb, superscriptaddress]{revtex4-2}
\usepackage{graphicx}
\usepackage{dcolumn}   
\usepackage{bm}        
\usepackage{hyperref}
\usepackage{placeins}
\usepackage[caption=false]{subfig}
\newcommand{\FastDr}{$2.9 \times 10^{-8}$}

\usepackage{colortbl}

\begin{document}
\title{Energetics of Kondo screening meltdown in topological and trivial Kondo insulators}
\author{Jaime Zendejas}
\affiliation{Department of Physics and Astronomy, California State University, Long Beach, Long Beach, California 90840, USA}
\email{jaime.zendejas01@student.csulb.edu}

\author{Sarah E. Grefe}
\affiliation{Department of Physics and Astronomy, California State University, Long Beach, Long Beach, California 90840, USA}

\date{\today}

\begin{abstract}
We examine how the strong topological Kondo insulator (sTKI) and the trivial Kondo insulator (trivial KI) surfaces respond differently from their interiors to an ultrafast laser pulse, and which pulse properties control Kondo screening meltdown. We construct a time-dependent auxiliary-boson mean-field 64-layer slab Hamiltonian model on an Anderson lattice. The slab is driven with an ultrafast laser pulse and dynamics recorded, including layer-resolved values for the auxiliary-boson amplitudes and energy deposition, where the auxiliary-boson amplitude measures the strength of the Kondo screening. We find, in the low-carrier-frequency regime ($\omega \le 3 \, t_c/\hbar$, where $t_c$ is the conduction-electron hopping), the surface layers meltdown first. By varying carrier frequency and amplitude of the pulse with fixed duration, we move peak electric field and fluence together while per-layer deposited energy does not follow them; doubling duration at the same carrier frequencies and amplitudes raises fluence and absorbed energy at fixed peak field. Different outcomes are found at fixed peak field and fixed fluence, ruling these out as the control for Kondo screening meltdown. At $\omega \le2.5 \, t_c/\hbar$, in each layer, deposited energy separates melted from intact Kondo screening with 99.81\% accuracy, and runs with matched deposited energy show the same outcome. The surface layer melting begins once it has absorbed about its hybridization energy, up to $1.17E_{\mathrm{Hyb}}$, where each layer's hybridization energy is the change in energy between the hybridized and decoupled states. The interior layers melt after absorbing between $1.13E_{\mathrm{Hyb}} \text{ and }1.37E_{\mathrm{Hyb}}$. Including another sTKI and trivial KI slab pair with different \textit{f}-level energies (computed only at $\omega=1$), we find that the melting threshold moves both within and across topological phases with the changing \textit{f}-level energy and is not set by topology alone.
\end{abstract}

\maketitle

\section{Introduction}
With the widespread use of laser pulses as a method of inspecting condensed matter system dynamics, the question of how this pulse may itself alter the system state becomes of increasing importance \cite{Demsar2006,Pokharel2021}. Using time-resolved angle-resolved photoelectron spectroscopy (trARPES) it has been shown that ultrafast light is capable of melting an ordered state \cite{Schmitt2008Science321} and is able to induce partial dehybridization in the $f$ and $d$ states of the heavy-fermion system YbRh$_2$Si$_2$ \cite{Leuenberger2018PRB97}. Similarly, a terahertz pulse has been shown to disrupt Kondo singlets in CeCu$_{6-x}$Au$_x$, suppressing the heavy-fermion state, which recovers after about 6~ps \cite{Wetli2018}. The interest in ultrafast pulses also extends to the area of topological phase transitions. Chacón et al. predicted that high-harmonic emission from a circularly polarized light pulse can distinguish topological phases in the Haldane model \cite{Chacon2020CircularDichroism}.

Theoretical work has been done that predicts laser driving is able to suppress Kondo screening in bulk Kondo insulators. Ultrafast laser pulses above a threshold field cause ``transient melting of Kondo coherence phase'' \cite{Zhu2021PRB103}, and a steady high-frequency laser lowers the Kondo temperature of topological Kondo insulators (TKIs) as the laser intensity increases \cite{PhysRevB.96.115120}. Furthermore, Kondo screening at the surface has been predicted to melt first in equilibrium. Specifically,  the authors of Ref.~\cite{Alexandrov2015} predicted complete surface-first Kondo meltdown in TKIs with their auxiliary-boson mean-field theory slab Hamiltonian model by way of the surface auxiliary-boson amplitude collapsing to zero while the interior amplitudes remain finite when the temperature of their equilibrium system was raised above the surface Kondo temperature. As well, the surface-first nature of the Kondo screening breakdown exists beyond standard mean-field theory approximated models. Real-space dynamical mean-field calculations on a 20-layer slab Hamiltonian find the surface layer of a TKI far more strongly correlated than the bulk layers, and that the surface $f$ electrons lose coherence well below the temperature that the bulk gap closes \cite{Peters2016}. Experimentally, the first known Kondo insulator, SmB$_6$ \cite{PhysRevLett.22.295}, was studied in an X-ray absorption experiment that found the Sm valence is higher at the surface than the bulk, a result that is interpreted as a surface-first Kondo meltdown \cite{Chen2018}. Quantum oscillation measurements on SmB$_6$ have also been explained using surface-first Kondo meltdown \cite{Erten2016}.

The topic of TKIs has seen increasing interest in part due to them being predicted to conduct at their surfaces while remaining an insulator in the bulk. TKIs were first proposed in 2010 as a subset of Kondo insulators that possess a topologically nontrivial distinction from the vacuum \cite{PhysRevLett.104.106408}. Created by the strong spin-orbit coupling of Kondo insulators \cite{PhysRevLett.104.106408, Dzero2012}, this distinction is proposed to lead to surface states that are metallic and helical with spin-texture locked to momentum \cite{PhysRevB.90.155314,PhysRevLett.115.156405, Xu2014}. Kondo insulators are classifiable via calculation of the $Z_2$ topological indices and separate into the categories of strong topological Kondo insulator (sTKI), weak topological Kondo insulator (wTKI), and trivial Kondo insulator (trivial KI) \cite{PhysRevLett.104.106408, Fu-Kane2007PRL, TeoFuKane2008, FuKane2007PRB, FuKane2006}.

Here we investigate the layer-resolved Kondo screening meltdown dynamics of Kondo insulators in the sTKI and trivial KI phases. To do so, we take the equilibrium auxiliary-boson mean-field slab Hamiltonian \cite{Alexandrov2015}, restrict it to nearest-neighbor hopping, extend it to include time dependence, and drive it with a circularly polarized ultrafast laser pulse. Auxiliary-boson (slave-boson) and large-$N$ mean-field theories are well established \cite{Coleman1984, readnewns1983, NewnsRead1987, MillisLee1987, Coleman1987}. Additionally, time-dependent mean-field theory in correlated electron systems has precedent in the time-dependent Gutzwiller approximation \cite{PhysRevLett.105.076401, seibold2001}. By way of the slab Hamiltonian model, we are able to resolve the surface and bulk dynamics of the driven system, extending previous work done on driven Kondo insulator systems that treated the bulk only \cite{PhysRevB.96.115120, Zhu2021PRB103}. We also make note of closely related work that used time-dependent mean-field theory to show Kondo screening meltdown and induced antiferromagnetic order in a pulse-driven bulk metallic Kondo lattice \cite{Fauseweh2025}. The driving pulse in the previous work has been quantified using different measures such as the peak field \cite{Zhu2021PRB103}, the drive amplitude \cite{PhysRevB.96.115120}, or the absorbed energy \cite{Pokharel2021}, which move together at fixed pulse carrier frequency and duration. For this reason we use our extended model to ask which of these measures controls the meltdown.

This paper is outlined as follows. Section.~\ref{Model} discusses the construction of the slab Hamiltonian and constant parameters used therein. In Section.~\ref{Methods} we describe the theoretical methods used. These include the Peierls shift, the auxiliary-boson equation of motion, a definition of the hybridization energy, and two methods to classify the topological phase. Section.~\ref{Results & Discussion} then covers our main results and their discussion. We show that in our low-frequency regime, the Kondo screening in a given layer moves causally with energy deposited into that layer, and that the threshold for meltdown is about the hybridization energy. As well, we discuss the apparent effects of topological phase on the threshold, and the determination that a parameter correlated with the $f$-level energy is moving the threshold. Finally, we discuss an experimental setup that can be used to confirm our results, provide a summary, and present a future direction of work in Section.~\ref{Discussion:Experiments and Future Work}.
\section{Model}\label{Model}
\subsection{Slab Hamiltonian}\label{Model: Slab Hamiltonian}
We model our system beginning with the Anderson-Lattice Hamiltonian:
\begin{equation}
    \begin{split}
    \mathcal{H} &= \sum_{ij\sigma} \{t_{c,ij} - \mu\delta_{ij}\} c_{i\sigma}^{\dagger} c_{j\sigma} \\
    &+ \sum_{ij\sigma} \{t_{f,ij} + (\tilde\epsilon_f - \mu)\delta_{ij}\} f_{i\sigma}'^{\dagger} f'_{j\sigma} \\
    &+ \sum_{ij\sigma\sigma'} \{V_{ij\sigma\sigma'} c_{i\sigma}^{\dagger} f'_{j\sigma'} + \text{H.c.}\} + U \sum_i n_{i\uparrow}^{(f)} n_{i\downarrow}^{(f)}
    \end{split}
    \label{Anderson-Lattice H with U}
\end{equation}
and then use an auxilliary-boson mean-field treatment \cite{PhysRevB.96.115120, Coleman1984, Coleman1987, NewnsRead1987, MillisLee1987}, taking:
\begin{equation}
    f_{i\sigma}'^{\dagger} = f^\dagger_{i\sigma}b_i
    \label{Aux Boson Amplitude}
\end{equation}
where $f^\dagger_{i\sigma}$ is a pseudofermion and $b_i$ is the auxiliary-boson tracking the empty $f$-orbital, with both subjected at each site to the constraint equation
\begin{equation}
    \begin{split}
        \sum_\sigma f^\dagger_{i\sigma}f_{i\sigma} + b^\dagger_i b_i = nQ 
    \end{split}
    \label{Aux Boson Constraint}
\end{equation}
with $nQ = 1$ here to forbid double-occupancy, representing the $U \rightarrow\infty$ limit.
This results in the bulk mean-field Hamiltonian:
\begin{equation}
    \mathcal{H}_{\text{MF}}(\mathbf{k}) = \begin{pmatrix} (\epsilon_c(\mathbf{k}) - \mu)\mathbf{1} & b^* V_{\text{tot}}(\mathbf{k}) \\ b\, V_{\text{tot}}^{\dagger}(\mathbf{k}) & (|b|^2 \epsilon_f(\mathbf{k}) + \tilde\epsilon_f + \lambda - \mu)\mathbf{1} \end{pmatrix}
\end{equation}
with spinor basis:
\begin{equation}
\begin{split}
\Psi_k \equiv \begin{pmatrix} c_{k\uparrow} \\ c_{k\downarrow} \\ f_{k\uparrow} \\ f_{k\downarrow} \end{pmatrix}, \qquad
\Psi_k^{\dagger} = \begin{pmatrix} c_{k\uparrow}^{\dagger} & c_{k\downarrow}^{\dagger} & f_{k\uparrow}^{\dagger} & f_{k\downarrow}^{\dagger} \end{pmatrix}
\end{split} \label{bulk spinor basis}
\end{equation}
where $\tilde{\epsilon}_f$ is the on-site \textit{f}-level term, $\mu$ is the chemical potential, and the Fourier transformed terms are: $\epsilon_c(\mathbf{k})$, the conduction electron hopping term,  $\epsilon_f(\mathbf{k})$, the $f$-electron hopping term,  and $V_{tot}(\mathbf{k})$, the hybridization matrix. $\epsilon_c(\mathbf{k})$, $\epsilon_f(\mathbf{k})$, and $V_{tot}(\mathbf{k})$ are defined as follows, and can be decomposed into in-plane, $\mathbf{k_\parallel}$, components and the $k_z$ component.
\begin{equation}
        \begin{split}
            \epsilon_c(\mathbf{k}) &= -2t_c(\cos{k_x} +\cos{k_y} +\cos{k_z}) \\
            &= \epsilon_{c}(\mathbf{k}_\parallel) - 2t_c\cos{k_z}\\[6pt]
            \epsilon_f(\mathbf{k}) &= -2t_f(\cos{k_x} +\cos{k_y} +\cos{k_z}) \\
            &= \epsilon_{f}(\mathbf{k}_\parallel) - 2t_f\cos{k_z}\\[6pt]
            V_{\text{tot}}(\mathbf{k})&= V(a_1\sin{k_x}\sigma_x + a_2\sin{k_y}\sigma_y + a_3\sin{k_z}\sigma_z)\\
            &= V_{\text{tot}}(\mathbf{k}_\parallel) + Va_3\sin{k_z}\sigma_z \\
        \end{split}
        \label{Decomposing 4x4 Bulk Bloch step 1}
\end{equation}
Where the Brillouin zone spans $k_i \in [0, 2\pi)$, and we work in reduced units, letting $\hbar = e = a_0 = 1$ with $a_0$ being the lattice constant. Discrete grid points are determined by $\mathbf{k}_\parallel = 2\pi(i, j)/n_{k, 2D}$, with $i, j = 0,1...n_{k,2D} - 1$ and $n_{k,2D}$ defined in Table.~\ref{tab:params}. All energies are then measured in units of the conduction-electron hopping term, $t_c$, and crystal momenta are dimensionless. Giving the decomposed Hamiltonian:
\begin{equation}
    \begin{split}
    &\mathcal{H}_{\text{MF}}(\mathbf{k}_\parallel, k_z) = \mathcal{H}_{\text{MF}}(\mathbf{k}_\parallel) + \\[8pt]
    &\qquad\begin{pmatrix} (- 2t_c\cos{k_z})\mathbf{1} & b^* (Va_3\sin{k_z}\sigma_z) \\ b\, (Va_3\sin{k_z}\sigma_z)^{\dagger} & (|b|^2 (- 2t_f\cos{k_z}))\mathbf{1} \end{pmatrix}
    \end{split}
\end{equation}
In this form we make progress to the slab Hamiltonian by next defining an inter-layer hopping matrix \cite{LopezSancho1985}, $H_{01}$:
\begin{equation}
    \begin{split}
        H_{01} &= \begin{pmatrix}
            -t_c\mathbf{1} & -\frac{i}{2}b^*Va_3\sigma_z \\
            -\frac{i}{2}bVa_3\sigma_z & -|b|^2t_f\mathbf{1}
        \end{pmatrix}
    \end{split}
\end{equation}
such that:
\begin{equation}
    \begin{split}
        \mathcal{H}_{\text{MF}}(\mathbf{k}_\parallel, k_z) = \mathcal{H}_{\text{MF}}(\mathbf{k}_\parallel) + H_{01}e^{ik_z} + H_{01}^\dagger e^{-ik_z}
    \end{split}
    \label{Decomposing 4x4 Bulk Bloch step 2}
\end{equation}
We then define a layer dependent spin basis $\Psi_{k_\parallel, n}, \Psi^\dagger_{k_\parallel, n}$ where:
\begin{equation}
    c_{k_\parallel n \sigma} = \frac{1}{\sqrt{N_\parallel}}\sum_{\mathbf{r}_{\parallel}}e^{-i\mathbf{k}_\parallel \cdot \mathbf{r}_\parallel}c_{(\mathbf{r}_\parallel, z=n)\sigma}
\end{equation}
and so on for $c^\dagger_{k_\parallel n \sigma}$, $f_{k_\parallel n \sigma}$, and $f^\dagger_{k_\parallel n \sigma}$, and apply an inverse Fourier transform along the terminating z-direction \cite{Asboth2016}, giving us:
\begin{equation}
    \mathcal{H}^{slab}_{\text{MF}}(\mathbf{k}_\parallel) = \begin{pmatrix}
        \mathcal{H}_{\text{MF}}(\mathbf{k}_\parallel) & H_{01} &  &  &\\
        H^\dagger_{01} & \mathcal{H}_{\text{MF}}(\mathbf{k}_\parallel) & H_{01} &  &\\
         & H^\dagger_{01} & \ddots & H_{01} & \\
         &  & H^\dagger_{01} & \mathcal{H}_{\text{MF}}(\mathbf{k}_\parallel)
    \end{pmatrix}
    \label{n-layer H without layer-dependent operators}
\end{equation}
We now promote self-consistent parameters $b$ and $\lambda$ to layer dependent parameters $b_n$ and $\lambda_n$ inside $H_{01}$ and $\mathcal{H}_{\text{MF}}(\mathbf{k}_\parallel)$ \cite{Alexandrov2015}.
\begin{equation}
    \begin{split}
        &H_{01} \rightarrow H_{01}^{(n, n+1)} \\[10pt]
        &= \begin{pmatrix}
            -t_c\mathbf{1} & -\frac{i}{2}b^*_{n+1}Va_3\sigma_z \\
            -\frac{i}{2}b_nVa_3\sigma_z & -b^*_{n+1}b_nt_f\mathbf{1}
        \end{pmatrix} \\[10pt]
    \end{split}
    \label{Promoting H01 to layer-dependent form}
\end{equation}
\begin{equation}
    \begin{split}
        &\mathcal{H}_{\text{MF}}(\mathbf{k}_\parallel) \rightarrow \mathcal{H}_{\text{MF}}^n(\mathbf{k}_\parallel) \\[10pt]
        &= \begin{pmatrix} (\epsilon_c(\mathbf{k}_\parallel) - \mu)\mathbf{1} & b_n^* V_{\text{tot}}(\mathbf{k}_\parallel) \\ b_n\, V_{\text{tot}}^{\dagger}(\mathbf{k}_\parallel) & (|b_n|^2 \epsilon_f(\mathbf{k}_\parallel) + \tilde\epsilon_f + \lambda_n - \mu)\mathbf{1} \end{pmatrix} \\
    \end{split}
    \label{Promoting H_MF to layer dependent form}
\end{equation}
Producing the slab Hamiltonian:
\begin{equation}
    \begin{split}
        &\mathcal{H}^{slab}_{\text{MF}}(\mathbf{k}_\parallel) = \\[10pt]
    &\begin{pmatrix}
        \mathcal{H}^1_{\text{MF}}(\mathbf{k}_\parallel) & H^{(1,2)}_{01} &  &  &\\
        (H^{(1,2)}_{01})^\dagger & \mathcal{H}^2_{\text{MF}}(\mathbf{k}_\parallel) & H^{(2,3)}_{01} &  &\\
         & (H^{(2,3)}_{01})^\dagger & \ddots & H^{(N_z-1, N_z)}_{01} & \\
         &  & (H^{(N_z-1, N_z)}_{01})^\dagger & \mathcal{H}^{N_z}_{\text{MF}}(\mathbf{k}_\parallel)
    \end{pmatrix}
    \end{split}
    \label{n-layer H with layer-dependent operators}
\end{equation}
At this point we impose the radial gauge ($b_n\in \mathbb{R}_{\geq 0}$ \cite{readnewns1983}), allowed by the local $U(1)$ symmetry of the auxiliary-boson representation, where the phase is absorbed into $\lambda_n$ \cite{NewnsRead1987}. Additionally we make note that we work at $T=0$, and define $F$, the mean-field free energy as:
\begin{equation}
    F = \frac{1}{N_k}\sum_{\mathbf{k}_\parallel}
      \big\langle \mathcal{H}^{slab}_{\text{MF}}(\mathbf{k}_\parallel)\big\rangle
    + \sum_{n} \lambda_n\big(b_n^{2} - nQ\big)
    \label{constrained energy functional}
\end{equation}
Then, the chemical potential $\mu$, and layer-dependent parameters $b_n$ and $\lambda_n$ used in the slab Hamiltonian are solved for self-consistently using the filling condition \eqref{Saddle Point - filling} and the saddle point equations \eqref{Saddle point - Lambda Res} and \eqref{Saddle Point - b res}:
\begin{equation}
    \begin{split}
        \frac{\partial F}{\partial\lambda_n} &= \frac{1}{N_k}\sum_{\mathbf{k}_\parallel}n_{f,n} + (b_n^2 - nQ) =0
    \end{split}
    \label{Saddle point - Lambda Res}
\end{equation}
\begin{equation}
    \begin{split}
        \frac{\partial F}{\partial b_n} &= \frac{\partial}{\partial b_n} \bigg[\frac{1}{N_k}\sum_{\mathbf{k}_\parallel} \langle \mathcal{H}^{slab}_{\text{MF}}(\mathbf{k}_\parallel) \rangle \bigg] + 2\lambda_n b_n =0
    \end{split}
    \label{Saddle Point - b res}
\end{equation}
Here  $\langle \mathcal{H}^{slab}_{\text{MF}}(\mathbf{k}_\parallel) \rangle$ denotes the $T = 0$ ground-state expectation and $n_{\mathbf{k}_\parallel n f } = \sum_\sigma \langle f^\dagger_{\mathbf{k}_\parallel n\sigma} f_{\mathbf{k}_\parallel n\sigma}\rangle$ is the $f$ occupation of layer n at $\mathbf{k}_\parallel$.
\begin{equation}
    N_e(\mu) \equiv \frac{1}{N_k}\sum_{\mathbf{k}_\parallel}\sum_{m=1}^{4N_z}
        \Theta\!\left(-E_m(\mathbf{k}_\parallel)\right) = 2N_z 
    \label{Saddle Point - filling}
\end{equation}
where $E_m(\mathbf{k}_\parallel)$ are the $4N_z$ eigenvalues of $\mathcal{H}^{slab}_{\text{MF}}(\mathbf{k}_\parallel)$, which already carries $-\mu$ on its diagonal, $N_k$ is the number of in-plane $k$ points, and $\Theta$ is the Heaviside step. This holds the slab at half filling, $2N_z$ electrons per in-plane unit cell. At $T=0$, on a finite grid, Eq.~\eqref{Saddle Point - filling} determines $\mu$ only up to the the window between grid levels; we place $\mu$ at the top of that window, immediately below the lowest unoccupied state. Because $\mu$ enters $\mathcal{H}^{slab}_{\text{MF}}$ as a multiple of the identity, any choice within the gap leaves the occupied subspace, the converged $\{b_n,\lambda_n\}$, and the subsequent time evolution unchanged. The window itself is determined by the specific grid points $\mathbf{k}_\parallel$ samples, making $\mu$ a property of the grid rather than a converged physical quantity. 
The remaining constant parameters are then detailed in Table \ref{tab:params}, where the strong and trivial classifications are derived from computed topological invariants \cite{FuKane2007PRB, Fu-Kane2007PRL} discussed further in Sec.~\ref{Topological Phase Classification}.

\begin{figure}[]
    \centering
    \setlength{\tabcolsep}{2pt} 
    \renewcommand{\arraystretch}{0.85}

    \makebox[1.5em][l]{(a)}\label{fig:Band Structures:(a)}%
    \includegraphics[width=0.9\columnwidth]{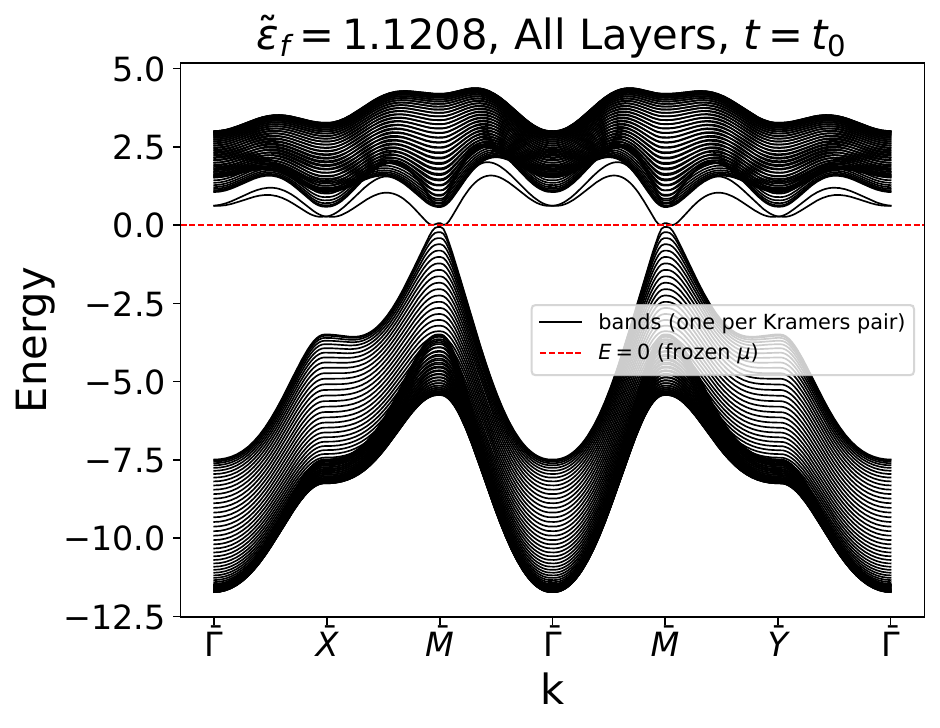}\par
    \medskip
    \makebox[1.5em][l]{(b)}\label{fig:Band Structures:(b)}%
    \includegraphics[width=0.9\columnwidth]{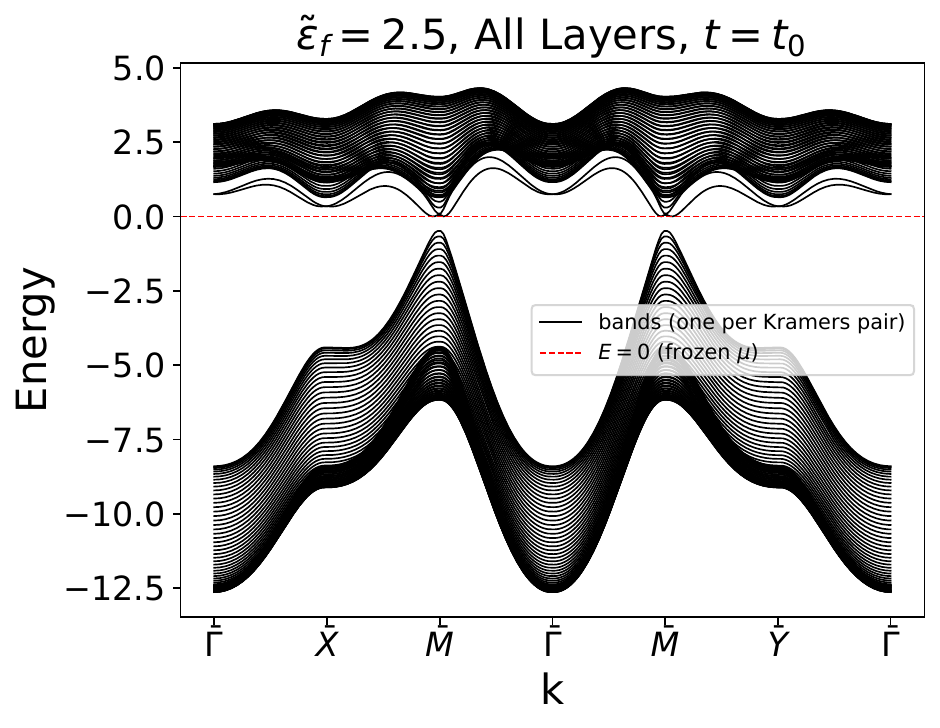}
    \caption{Layer-dependent Energy Eigenvalues plotted through a high-symmetry contour for the (a) sTKI ($\tilde\epsilon_f=1.1208$) and (b) trivial KI ($\tilde\epsilon_f=2.5$). Notably, the gapless-surface is only present in the sTKI.}
    \label{fig:Band Structures}
\end{figure}

Diagonalization of the initial static Hamiltonian reveals layer-dependent energy eigenvalues which immediately reveal a visual distinction between the sTKI and trivial KI phases. This distinction is seen as the gapless-surface in the band structures (Fig.~\ref{fig:Band Structures}).

\begin{table}
\caption{\label{tab:params}Parameters for the strong TKI and trivial KI calculations. Energies are in units of $t_c$. $\textit{l}_d =12,24$ for the standard and doubled pulse durations respectively.\\ $^{[\dagger]}$ See Section.~\ref{subsection: validation table}.}
\begin{ruledtabular}
\begin{tabular}{l l D{.}{.}{3.2} D{.}{.}{3.2}}
Symbol & Description & \multicolumn{1}{c}{Strong TKI} & \multicolumn{1}{c}{Trivial KI} \\
\colrule
\multicolumn{4}{l}{\textit{Hamiltonian parameters}} \\
$t_c$                   & $c$-electron hopping     & 1.0   & 1.0           \\
$t_f$                   & $f$-electron hopping     & -0.2  & -0.2          \\
$V$                   & Hybridization strength   & 1.5   & 1.5           \\
$\mu$                   & Chemical Potential   & 5.479   & 6.392           \\
$\tilde\epsilon_f$      & $f$-level energy         & 1.1208  & 2.5000      \\[4pt]
\multicolumn{4}{l}{\textit{Lattice and numerical parameters}}              \\
$a_0$                   & lattice constant  & 1     & 1  \\ 
$a_1$                   & $x$-hybridization anisotropy  & 2     & 2             \\
$a_2$                   & $y$-hybridization anisotropy  & 2     & 2             \\
$a_3$                   & $z$-hybridization anisotropy  & 4     & 4             \\
$N_z$                   & Slab thickness (layers)  & 64    & 64            \\
$n_{k,\text{2D}}$       & In-plane $k$-grid size   & 40    & 40            \\
$\Delta t$              & Time step spacing$^{[\dagger]}$  &   \propto \frac{1}{\omega A}  & \propto \frac{1}{\omega A}            \\
$t_{\text{max}}$        & Final Time Step$^{[\dagger]}$    & (\textit{l}_d\pi+20)\frac{\hbar}{t_c}     & (\textit{l}_d\pi+20)\frac{\hbar}{t_c} \\
\end{tabular}
\end{ruledtabular}
\end{table}
\FloatBarrier
\section{Methods}\label{Methods}
\subsection{Peierls shift and vector potential}\label{Methods: Peierls Shift and Vector Potential}
We apply a circular pulse via implementing a Peierls shift to the slab Hamiltonian \cite{Peierls1933}, where in the units of Sec.~\ref{Model: Slab Hamiltonian} $\mathbf{A}(t)$ is a dimensionless quantity and relates to the physical vector potential $A_{\text{phys}}$, by $\mathbf{A} = (e a_0/\hbar)
\mathbf{A}_{\text{phys}}$: 
\begin{equation}
    \mathcal{H}^n_{\text{MF}}(\mathbf{k}_\parallel) \rightarrow \mathcal{H}^n_{\text{MF}}(\mathbf{k}_\parallel-A_\parallel(t)) \label{Hslab(t) diagonal}
\end{equation}
on the diagonal and,
\begin{equation}
    H_{01}^{n, n+1} \rightarrow e^{-iA_z(t)}H_{01}^{n, n+1} \label{Hslab(t) off-diagonal}
\end{equation} 
on the off diagonal to form $\hat{H}^{slab}_{\text{MF}}(\mathbf{k}_\parallel, t)$. Additionally, because $\mathbf{A}(t)$ shares the same units as $\mathbf{k}_\parallel$, when $A(t)$ goes from $0$ to $2\pi$ this corresponds to a full traversal across the Brillouin-zone. The applied pulse is of normal incidence to the slab so that with the use of the Coulomb gauge we have $A_z=0$ and the z-direction current, $ \mathbf{\hat{J}}_{z}$,
\begin{equation}
    \begin{split}
        \mathbf{\hat{J}}_{z} &= \sum_{n=1}^{N_z-1} i(\Psi^\dagger_{k_\parallel, n}(H_{01}^{n, n+1})\Psi_{k_\parallel, n+1} -  H.C.) \\[10pt]
    \end{split}
\end{equation}
carries no phase/no Peierls factor ($\mathbf{\hat{J}}_{z}$ is formally and generally defined in equation \eqref{normal current operator} and derived in Appendix section \ref{Appendix: Current Operator Derivations}). \\
\newline
The components of the applied vector potential, $\mathbf{A}(t)$, are defined by
\begin{equation}
    \begin{split}
                A_i(t) = \operatorname{env}(t)\cdot(A_{i,s}\sin{(\omega t)} + A _{i, c}\cos{(\omega t)})
                \label{vector potential}
    \end{split}
\end{equation}
with $i = x, y, z$, the envelope, $\operatorname{env}(t)$, defined as
\begin{equation}
    \begin{split}
        \operatorname{env}(t) = \sin^2{(\frac{\omega t}{2 N_c})} \cdot\left( \Theta (-t)\Theta(t + \frac{2\pi N_c}{\omega}) \right),
    \end{split}
\end{equation}
$ N_c$ is the number of carrier cycles, times are measured in $\hbar/t_c$, and frequencies in $t_c/\hbar$. We set the angular frequency of the $\sin^2$ in our envelope to $\frac{\omega}{2  N_c}$ giving us a period of $T=\frac{\pi }{1}\frac{2 N_c}{\omega} = \frac{2\pi  N_c}{\omega}$. Comparing this to the period of the carrier wave, $T_c = \frac{2\pi}{\omega}$ we have $T / T_c = \frac{2\pi  N_c}{\omega}/\frac{2\pi}{\omega} =  N_c$. Therefore there are $N_c$ number of cycles of the carrier inside the envelope, hence the naming convention. \\ \newline
The circular polarization of the pulse is obtained by setting $A_{x,s} = \pm A_{y,c}$ and all other components to zero. In the case of, $A_{x,s} = + A_{y,c}$, we can show the carrier wave has clockwise rotation sense as follows. First, define the complex scalar, $\mathcal{A}(t)$:
\begin{equation}
    \begin{split}
        \mathcal{A}(t) &= A_x(t) + iA_y(t) = \operatorname{env}(t)\cdot iAe^{-i\omega t} \\
    \end{split}
\end{equation}
The electric-field is then $\mathcal{E} = -\partial_t\mathcal{A}$:
\begin{equation}
    \begin{split}
        \mathcal{E}(t) &= -\partial_t[\operatorname{env}(t)\cdot iAe^{-i\omega t} ] \\
        &= -Ae^{-i\omega t}\big(i\partial_t[\operatorname{env}(t)] + \omega\operatorname{env}(t)\big)
    \end{split} \label{electric field eq}
\end{equation}
Then finally, the rotation sense of this field is clockwise when $\frac{d}{dt}[\operatorname{arg}(\mathcal{E}(t))] < 0$. Examining the field we see
\begin{equation} 
    \begin{split}
        \frac{d}{dt}[\operatorname{arg}(-Ae^{-i\omega t})] = -\omega < 0.
    \end{split}
\end{equation}
and thus the rotation sense is clockwise. We then implement the convention that right-circular polarization (RCP) refers to the clockwise rotation sense and left-circular polarization (LCP) to anti-clockwise rotation sense. Equivalently, $A_{x,s} = + A_{y,c}$, is RCP and, $A_{x,s} = - A_{y,c}$, is LCP. \\ \newline
Lastly, we note that by \eqref{electric field eq}, the envelope reaches its maximum value at $t = -\pi\, N_c/\omega$, where $\operatorname{env} = 1$ and
$\partial_t\operatorname{env} = 0$. The peak field thus takes the form:
\begin{equation}
     \mathcal{E}_0 \equiv \max_t |\mathcal{E}(t)| = \omega A .
    \label{peak field}
\end{equation}
\subsection{Dynamics}\label{Methods: Dynamics}
\subsubsection{Auxiliary-boson equation of motion}\label{auxiliary-boson Equation of Motion}
We promote the auxiliary-boson to a coherent-state amplitude and derive the equation of motion from the promoted static mean-field Lagrangian with the Berry-term \cite{AltlandSimons2010, seibold2001, PhysRevLett.105.076401} (see Appendix \ref{Deriving boson equation of motion}):
\begin{equation}
    \begin{split}
        &id_tb_n = \lambda_n b_n + \Phi_n \qquad \qquad \text{where: }\Phi_n = \langle \frac{dH}{db^*_n}\rangle \\
    \end{split}\label{Complex boson/lambda EOM}
\end{equation}
So that,
\begin{equation}
    \lambda_n = -\operatorname{Re}{(\frac{\Phi_n}{b_n})} \qquad\&\qquad d_tb_n = +\operatorname{Im}{(\Phi_n)} \label{separated boson/lambda EOMs}
\end{equation}
Where the boson EOM sign, $\frac{\partial b_n}{\partial t} = +\operatorname{Im}(\Phi)$, is independently pinned as it is the only one which satisfies the constraint that each Hamiltonian sub-block containing $b_n^*$ independently validates $d_t(n_{f,n} +b_n^2) = 0$ (see Appendix \ref{Pinning boson EOM sign}). We then propagate the auxiliary-boson equation of motion using the \textit{Heun Scheme} described in Appendix \ref{Appendix: Heun Scheme Propagation}.
\subsubsection{Current operator and post-processing}
We have our in-plane, $\mathbf{\hat{J}}_\alpha$, and normal, $\mathbf{\hat{J}}_{z}$, current operators:
\begin{equation}
    \begin{split}
    \mathbf{\hat{J}}_\alpha &=  \sum_{n=1}^{N_z} \Psi^\dagger_{k_\parallel, n}\left[\frac{\partial [\mathcal{H}^n_{\text{MF}}(\mathbf{k}_\parallel - A_\parallel(t))]}{\partial (\mathbf{k}_\alpha )} \right]\Psi_{k_\parallel,n} 
    \end{split}
    \label{in-plane current operator}
\end{equation}
\begin{equation}
    \begin{split}    
    \mathbf{\hat{J}}_{z} &= \sum_{n=1}^{N_z-1} i(\Psi^\dagger_{k_\parallel, n}(e^{-iA_z(t)}H_{01}^{n, n+1})\Psi_{k_\parallel, n+1} -  H.C.)
    \end{split}
    \label{normal current operator}
\end{equation}
where both have been derived, with agreement, by two algebraically independent methods. The first using the lattice continuity equation and the second using the vector potential derivative form, $-\frac{\partial H(k,t)}{\partial A_\alpha}$ (see Appendix section \ref{Appendix: Current Operator Derivations} for derivations). \\ \newline
We then define our per-layer ratio metric, $r_n(A)$:
\begin{equation}
    \begin{split}
        r_n(A) = \frac{\langle b_n(t)\rangle_{t\in[0,t_{max}]}}{b_n(t_0)}
    \end{split}
\end{equation}
where we take the per-layer ratio of the mean, post-pulse, auxiliary-boson amplitude, $\langle b_n(t)\rangle_{t\in[0,t_{max}]}$, and the initial, pre-pulse, amplitude, $b_n(t_0)$ for a given pulse amplitude, $A$. 
\begin{figure*}[t]
    \centering
    \setlength{\tabcolsep}{1pt}
    \renewcommand{\arraystretch}{0.85}

    \begin{tabular}{ccc}
        \includegraphics[width=0.33\textwidth]{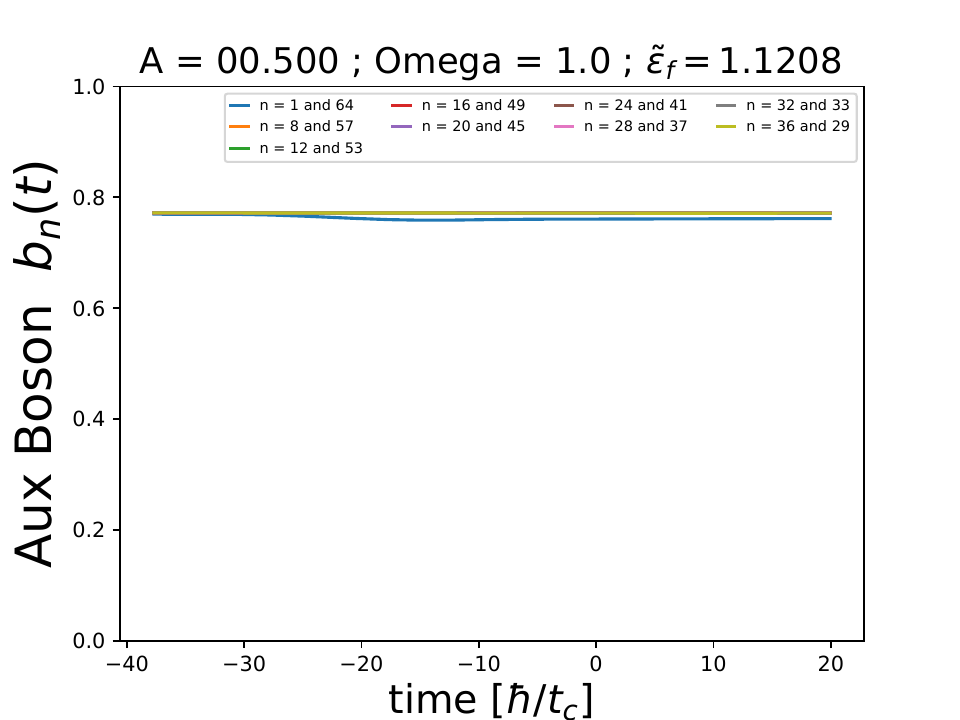} &
        \includegraphics[width=0.33\textwidth]{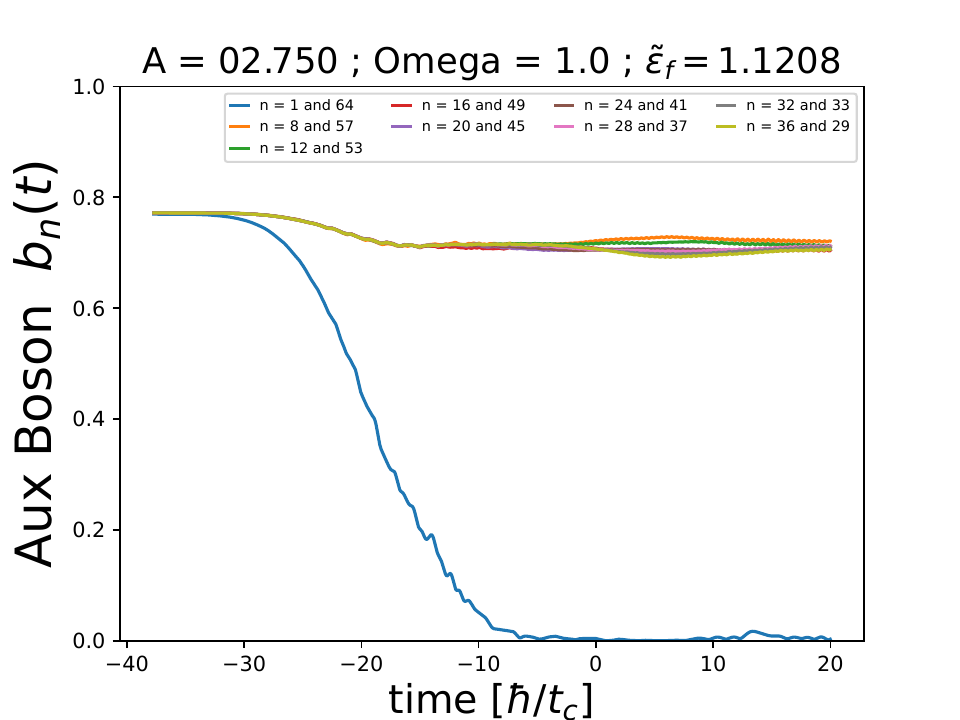} &
        \includegraphics[width=0.33\textwidth]{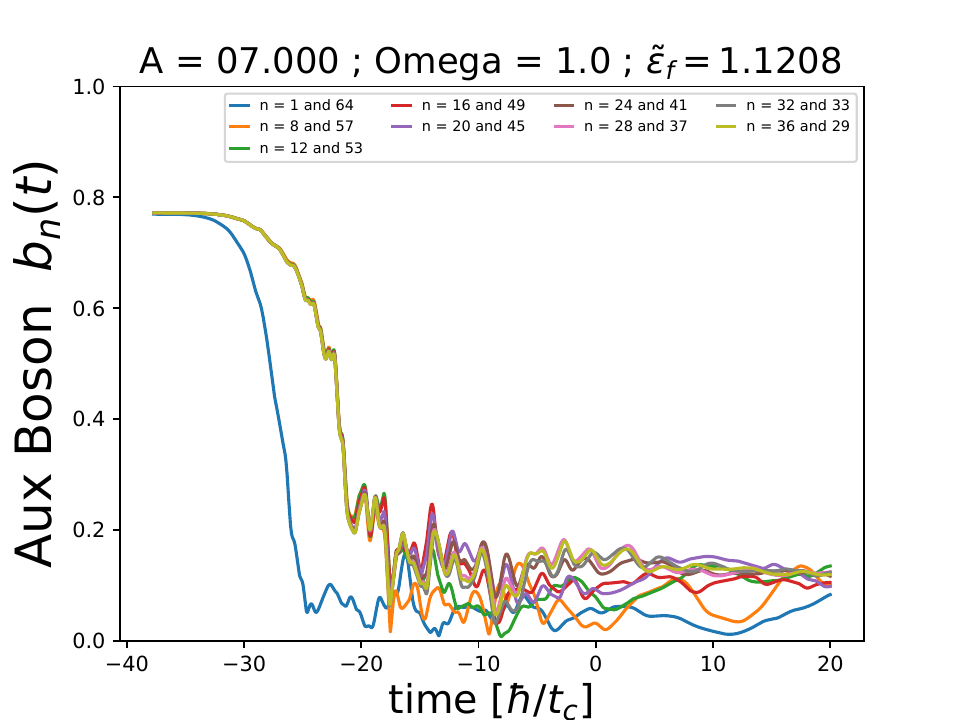} \\
        (a) & (b) & (c) \\[2pt]
        \includegraphics[width=0.33\textwidth]{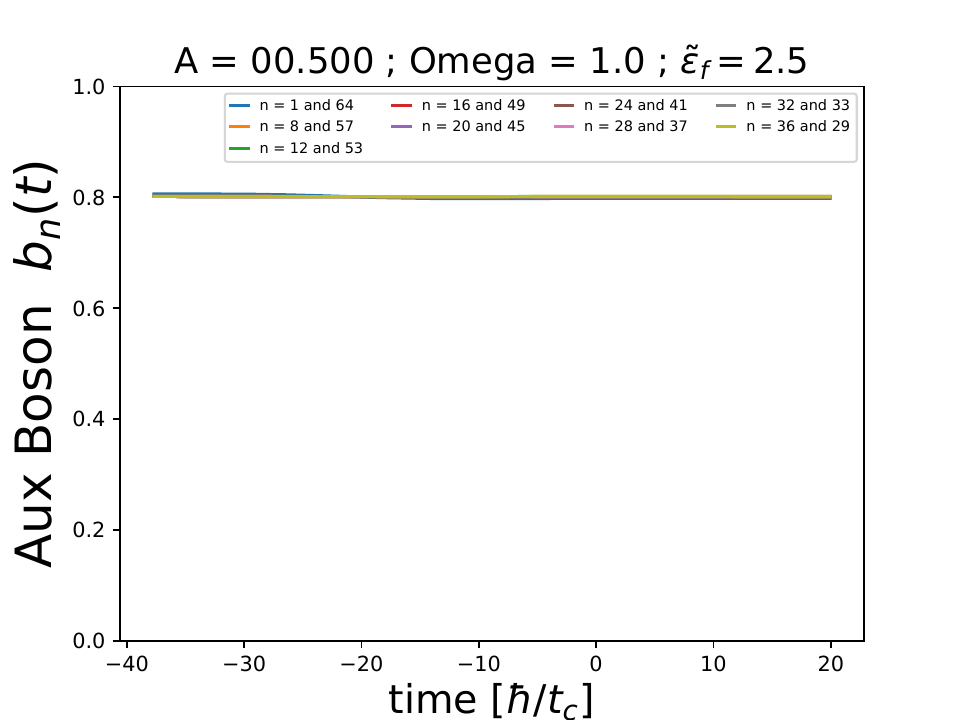} &
        \includegraphics[width=0.33\textwidth]{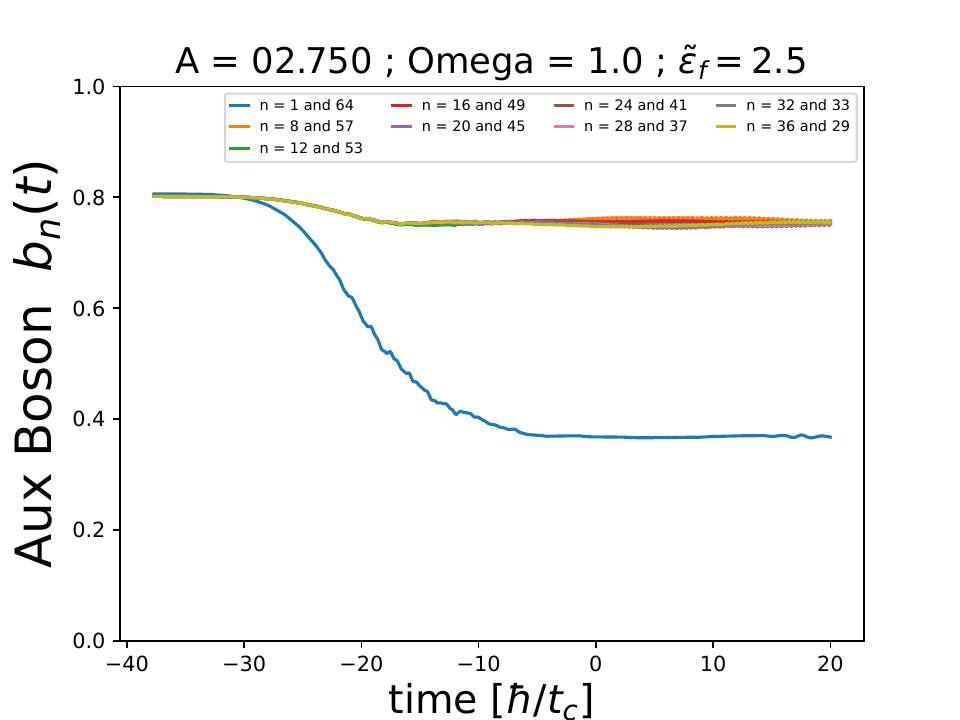} &
        \includegraphics[width=0.33\textwidth]{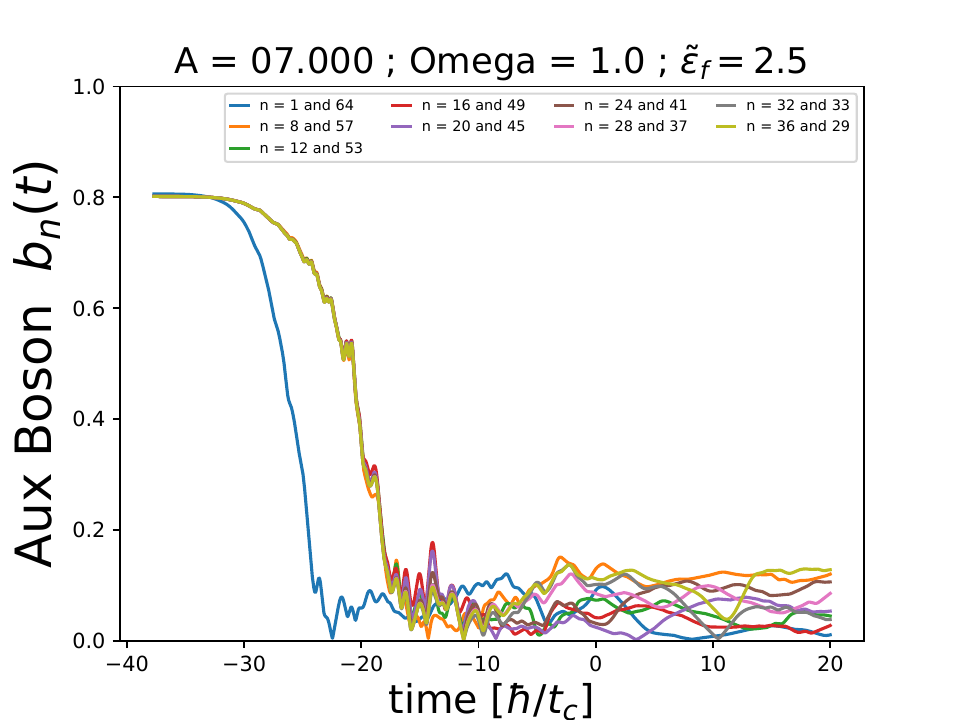} \\
        (d) & (e) & (f)
    \end{tabular}
    \vspace{-3pt}
    \caption{Surface-First Meltdown of the Kondo Screening under circularly polarized laser pulse of sufficient amplitude at fixed pulse frequency ($\omega=1 \, t_c/\hbar$) for the (a),(b),(c) strong topological Kondo insulator (sTKI) ($\tilde\epsilon_f=1.120800$) and the (d),(e),(f) trivial Kondo insulator (KI) ($\tilde\epsilon_f=2.500000$). (a),(d) No significant change in $b_n$ throughout the full run time at low pulse amplitude $A=0.5 \, \hbar/(ea_0)$.(b)(e) At intermediate pulse amplitude $A=2.75 \, \hbar/(ea_0)$, surface layers experience suppression of $b_n$, this suppression can bring $b_n$ down into a low plateau (b) while interior layers remain near initial values. (c),(f) At high pulse amplitudes $A=7.0 \, \hbar/(ea_0)$ all layers experience significant decrease of $b_n$ down into a low plateau. \\
    \textit{Note:} '$a_0$' in the above caption is the lattice constant, equal to $1$.}
    \label{fig:Surface-First Meltdown}
\end{figure*}
\subsection{Energetics}\label{subsection: energetics}
In this section we define the hybridization energy, $E_{\text{Hyb}}$, and the time-dependent per-layer energy deposition, $\Delta E_n(t)$. $E_{\text{Hyb}}$ is defined as the difference between the initial energy of the system of layer n, $E_n(t_0)$, and its energy when all auxiliary-boson amplitudes are set to zero, $E_n^{b=0}$:
\begin{equation}
    \begin{split}
        E_{\mathrm{Hyb},n} = E_n^{b=0} - E_n(t_0)
    \end{split}
\end{equation}
where $E_n^{b=0}$ is defined by:
\begin{equation}
    \begin{split}
         E_n^{(b=0)} &= \frac{2}{N_k}\sum_{\mathbf{k}_\parallel}\sum_{j=1}^{N_z}
  E_{cj}(\mathbf{k}_\parallel)\,\Theta\big(-E_{cj}(\mathbf{k}_\parallel)\big)\,|\psi_j(n)|^2
  + \tilde\epsilon_f
\\
&\text{with } \psi_j(n)=\sqrt{\tfrac{2}{N_z+1}}\,\sin\!\Big(\tfrac{nj\pi}{N_z+1}\Big), \\
   \end{split}
\end{equation}
where $\Theta(\mathit{x})$ is the zero-temperature Fermi-Dirac function, and the layer energy at any given time, including $t_0$, is given by:
\begin{equation}
    \begin{split}
        E_n(t') &= \operatorname{Re}\bigg(\frac{1}{N_k}\sum_{\mathbf{k}_{\parallel}}\big[\mathrm{Tr}_n\big(\rho(\mathbf{k}_{\parallel}, t') H^{\mathrm{slab}}_{\mathrm{MF}}(\mathbf{k}_{\parallel}, t')\big) \\ 
        &+ \mu \mathrm{Tr}_n(\rho(\mathbf{k}_{\parallel}, t'))\big]\bigg) + \lambda_n(t')\big(b_n^2(t') - 1\big)
    \end{split}
\end{equation}
where $\rho$ is the propagated density matrix, the product $\rho H$ goes over the full slab, and $\mathrm{Tr}_n$ refers to the partial trace:
\begin{equation}
    \mathrm{Tr}_n(\hat{A}) = \sum_{m} \hat{A}_{mm} \qquad \text{(with $m=4(n-1)+1,...,4n$)}.
\end{equation}
By taking the real part, each inter-layer bond's energy is split equally between the two layers connected to it, so that $\sum_n E_n = E + \mu N$ (where $E$ and $N$ are the per in-plane unit cell mean-field energy and particle number, respectively). 
Next, $\Delta E_n(t)$ at any given time, $t'$ is defined as
\begin{equation}
    \Delta E_n(t') = E_n(t') - E_n(t_0).
\end{equation}
Calculated this way we account not just for the energy directly deposited into a layer by the pulse but also for the energy transferred by neighboring layers.

\subsection{Topological phase classification}\label{Topological Phase Classification}
The topological phase of the material for each given parameter set was determined via two methods that will be described in this section. In our first method, we implement the $Z_2$ invariants calculation of Eqs.~(2.11) and (2.12) of Ref.~\cite{FuKane2007PRB} on each layer of the slab as a diagnostic. This is done by constructing a bulk Hamiltonian using the $b_n$ and $\lambda_n$ values of a given layer and calculating the associated bulk $Z_2$ invariants. This is done iteratively for all layers and the phase is then determined by examining the $Z_2$ indices of the central layers where the parameters have converged to their bulk values. The outermost layers can differ, because the surface Lagrange multiplier $\lambda_1$ lies $\approx 1$ below its interior value. In the trivial $\tilde\epsilon_f=2.5$ set, for example, each surface layer gives $(\nu_0;\nu_1\nu_2\nu_3)=(1;111)$, while the bulk layers give $(0;000)$. We treat such near-surface changes in $(b_n,\lambda_n)$ as a surface potential: it can shift the surface bands or split off new ones, but it cannot change the parity of their surface-band crossings (as used in the second-method), which is fixed by the bulk \cite{Fu-Kane2007PRL, TeoFuKane2008}. A strong topological Kondo insulator (sTKI) is then determined by those central layers producing $\nu_0 = 1$ with any values for $\nu_1,\nu_2$, and $ \nu_3$. The trivial Kondo insulator (KI) is determined by those central layers producing $(\nu_0;\nu_1\nu_2\nu_3) =(0;000)$. Lastly, the weak topological Kondo insulator (wTKI) phase is determined by $\nu_0=0$ with one or more non-zero values for $\nu_1,\nu_2,\nu_3$, we however do not include any parameter sets that produce the wTKI phase. This diagnostic is then confirmed using the second method. 

In the second method we follow Refs.~\cite{Fu-Kane2007PRL, FuKane2007PRB} using $\pi(\Lambda_a) = \delta(\Gamma_{a1})\delta(\Gamma_{a2})$ and $\pi_a \pi_b = \pm 1$. Where $\Lambda_a$ is a surface Brillouin zone time-reversal invariant momenta (TRIM) which is a projection of the pair of bulk TRIM $\Gamma_{a1}, \Gamma_{a2}$ that differ by \textbf{G}/2, into the plane perpendicular to $\mathbf{G}$ (in our case $\mathbf{G}=\mathbf{b}_3$). As well, the product $\pi_a \pi_b = \pm 1$ is $-1(+1)$ when the surface bands intersect an energy $E$ in the bulk gap an odd (even) number of times between surface TRIM $\Lambda_a$ and $\Lambda_b$. Making use of this and Eqs~(2.3),(2.11), and (2.12) of Ref.~\cite{FuKane2007PRB}, we count the crossings between surface TRIM, $\bar\Gamma$ and $\bar M$ to determine $Z_2$ invariant $\nu_0$ since,
\begin{equation}
    \begin{split}
        (-1)^{\nu_0} &= \delta_{(000)}\delta_{(001)}\delta_{(010)}\delta_{(011)}\\
        &\quad\times\quad\delta_{(100)}\delta_{(101)}\delta_{(110)}\delta_{(111)}\\
        (-1)^{\nu_0 +\nu_1} &= \delta_{(000)}\delta_{(001)}\delta_{(010)}\delta_{(011)}\\
         (-1)^{\nu_0 +\nu_1 + \nu_2} &= \delta_{(000)}\delta_{(001)}\delta_{(110)}\delta_{(111)} = \pi(\bar\Gamma)\pi(\bar M)
    \end{split}
\end{equation}
and, since $a_1 = a_2$ we have $C_4$-symmetry, and thus $\mathbf{b}_1$ maps onto $\mathbf{b}_2$ (the reciprocal lattice vectors) so that $\nu_1 = \nu_2$ giving $(-1)^{\nu_0 +\nu_1 + \nu_2} = (-1)^{\nu_0} = \pi(\bar\Gamma)\pi(\bar M)$. Additionally we count crossings between $\bar X$ and $\bar M$ to determine $\nu_1$ as $(-1)^{\nu_1} = \delta_{(100)}\delta_{(101)}\delta_{(110)}\delta_{(111)} = \pi(\bar X)\pi(\bar M)$. By this method we can count an odd (even) number of crossings past some arbitrary level, $E$, in the bulk gap between $\bar\Gamma$ and $\bar M$ to determine that we have $\nu_0=1(0)$, an sTKI (not an sTKI). As well, the crossings between $\bar X$ and $\bar M$ being odd (even) determine $\nu_1=\nu_2=1(0)$ allowing us to distinguish a weak topological Kondo insulator (wTKI) from a trivial KI. This count however is only valid when the slab is of sufficient thickness ($ N_z \gg \xi$, decay length of the surface states) such that the surfaces decouple. Additionally, because our slab is both time-reversal symmetric and inversion symmetric every slab level is twofold degenerate. As such, once the surfaces are decoupled, one partner sits on each surface and we only count each pair once. Performing both methods on each parameter set we find they agree in all cases. 

\section{Results and Discussion}\label{Results & Discussion}
\begin{figure}[]
    \centering
    \setlength{\tabcolsep}{2pt}
    \renewcommand{\arraystretch}{0.85}

    \makebox[1.5em][l]{(a)}\label{Fig:Surface Bump:(a)}%
    \includegraphics[width=0.95\columnwidth]{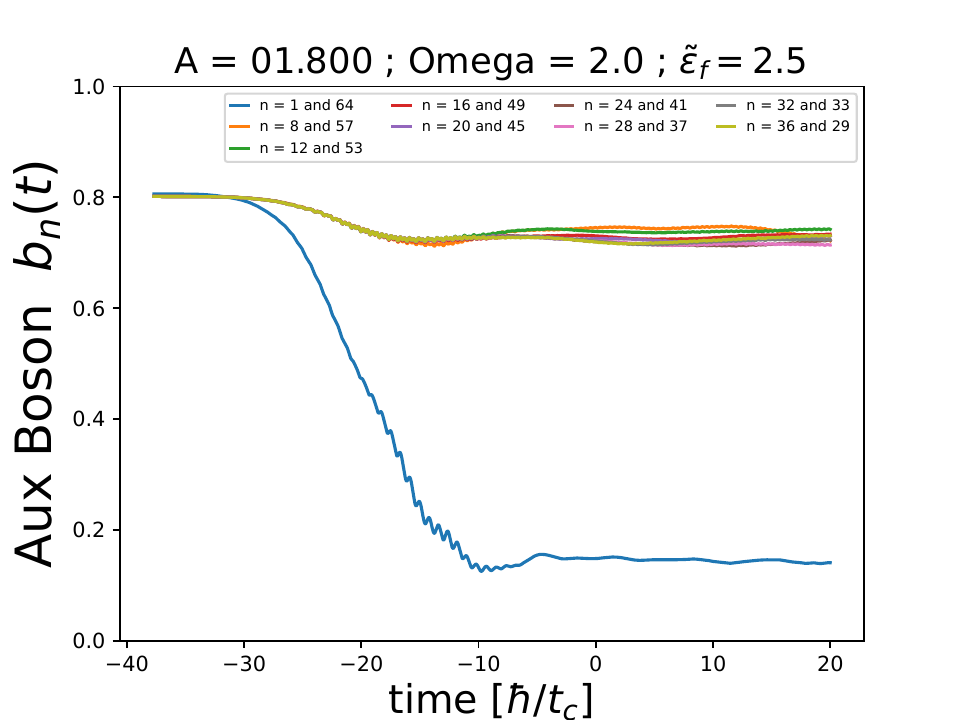}\par
    \medskip
    \makebox[1.5em][l]{(b)}\label{Fig:Surface Bump:(b)}%
    \includegraphics[width=0.95\columnwidth]{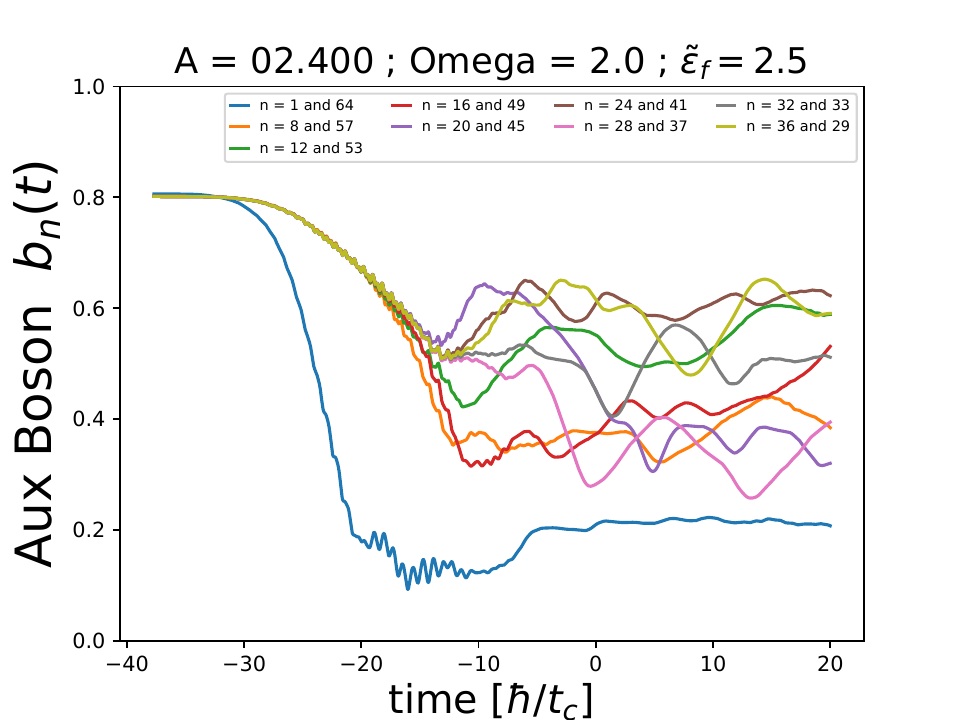}
    
    \caption{Per-Layer auxiliary-boson Amplitude, $b_n$, as a function of time where $-12\pi \hbar /t_c <t<0$ is during the pulse and $t>0$ is after the pulse has ended. $b_n(t)$ is plotted here for the trivial KI ($\tilde\epsilon_f=2.5$) with $\omega=2.0 \, t_c/\hbar$, at (a) $A=1.8 \, \hbar/(ea_0)$, and (b) $A=2.4 \, \hbar/(ea_0)$. In (a) $b_n$ of the surface layers ($n=1, 64$) falls to a low plateau and remains stable for the post-pulse window. In (b) the same $b_n$ initially comes down to the same level as in (a) but then rises to a higher plateau once the interior layers begin melting.}
    \label{fig:Surface Bump}
\end{figure}
\subsection{Per-layer auxiliary-boson amplitude response}\label{Results:auxiliary-boson Amplitude Response}
We record the time-profile of the per-layer auxiliary-boson amplitude, $b_n(t)$ for the duration of each applied laser pulse as well as a post-pulse response time. When applying the defined laser pulse (Eq.~\eqref{vector potential}) to the slab Hamiltonian we observe a surface-first meltdown of the Kondo screening characterized by the rapid decrease of $b_n$ from its initial, pre-pulse, value down to a low pseudo-stable plateau, post-pulse (Fig.~\ref{fig:Surface-First Meltdown}). This surface-first result is found in every run in the low-carrier-frequency regime ($\omega \le 3.0$), across both the sTKI and trivial KI phases, in which the pulse amplitude, $A$, is sufficient at the given carrier frequency, $\omega$, to collapse the Kondo screening. This melting as well begins at lower pulse amplitudes for the sTKI phase than needed for the melting of equal magnitude in the trivial KI phase. We examine this further in Sect.~\ref{Discussion:Non-Topological Nature of Threshold}. We also note that at $\omega>3.0$ this order breaks down and we observe interior layers melting ahead of the surface layers, however we do not investigate this regime in detail.

Additionally, we examine the behavior of $b_n(t)$ at the pulse amplitudes between the surface having melted and the interior layers melting. We find that at these intermediate pulse amplitudes there is an additional rise in the surface layer's value of $b_n$ (Fig.~\ref{fig:Surface Bump}) that forms a higher low-plateau. This becomes relevant in Appendix.~\ref{Appendix: per-layer ratios} as part of the discussion on how to place the meltdown threshold. In Fig.~\ref{fig:Surface Bump}(a) towards the end of the pulse, a slight bump can be seen in $b_{n=1}$ but does not persist or grow post-pulse as it does in Fig.~\ref{fig:Surface Bump}(b).

\subsection{Parameter scan, peak field, fluence, energy deposition and meltdown thresholds}\label{Results:Peak Field vs Fluence}
\begin{figure}[b]
    \centering
    \includegraphics[width=0.98\columnwidth]{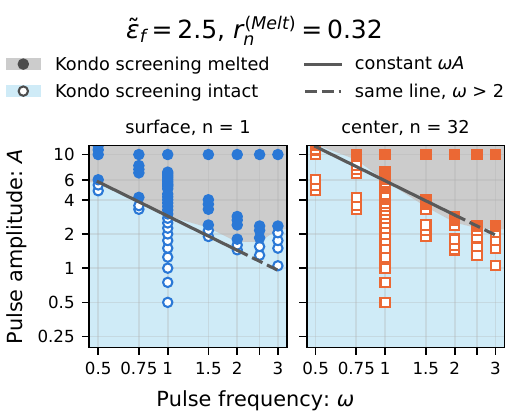}
    \caption{Pulse Amplitude, $A$, vs Pulse Frequency, $\omega$ parameter scan for the trivial KI ($\tilde\epsilon_f =2.50000$) examining the surface layers (Left) and center layers (Right). In the figure the solid-to-dashed line is constant peak field ($\omega A$) and the filled points represent runs in which the meltdown threshold, $r_n^{(Melt)} = 0.32$, has been reached. We note that for $0.75\leq\omega\leq2.0$ the meltdown follows constant peak electric field line closely, suggesting that peak electric field, fluence, or energy deposited by the laser pulse may control the meltdown threshold.}
    \label{fig:Param Scan reduced}
\end{figure}

In this section we use a Kondo screening meltdown threshold, $r_n^{(\text{Melt})} = 0.32$ (discussed in Appendix.~\ref{Appendix: per-layer ratios}) and perform parameter scans across values of pulse amplitude $(A)$ and pulse frequency $(\omega)$ for the surface layers (left) and center layers (right) to examine meltdown behavior (Fig.~\ref{fig:Param Scan reduced}). 
\begin{figure*}
    \centering
    \includegraphics[width=1.9\columnwidth]{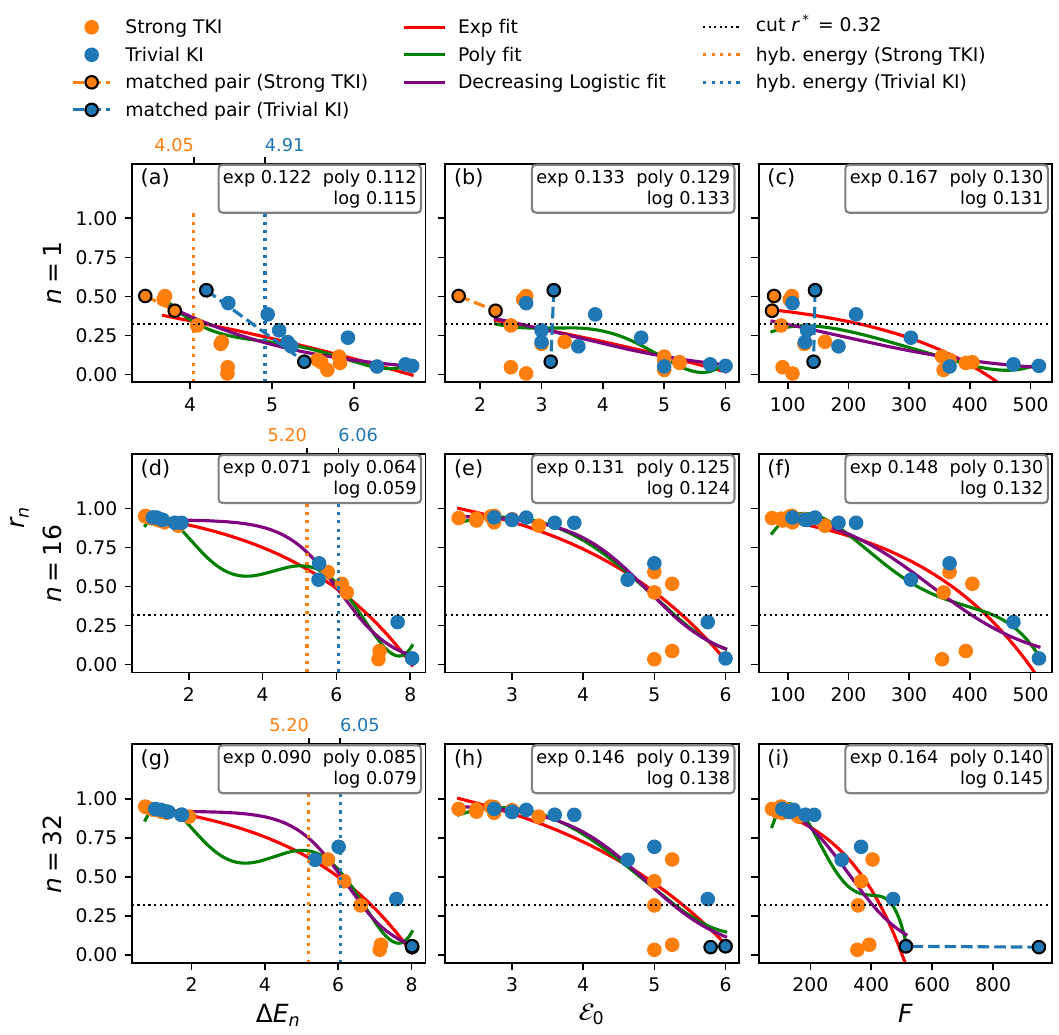}
    \caption{The per-layer ratio, $r_n$, as a function of the total energy deposited onto layer $n$, $\Delta E_n$, the peak electric field, $\varepsilon_0$, and the fluence, $F$ (from left to right) plotted for $n=1,16,$ and $32$. Each plot is additionally fitted using an exponential fit, polynomial fit, and a decreasing logistic fit. For each fit the root mean square (RMS) of the residuals is computed and across all layers and fits is at its minimal values when $r_n$ is plotted as a function of energy deposited. The vertical and horizontal dotted lines are the system hybridization energies, $E_{\text{Hyb}}$, and the meltdown ratio cut, $r^*$, respectively. Additionally, in the bottom row there is a matched pair where $\varepsilon_0$ and $\Delta E_n$ are fixed while $F$ is changed for the trivial KI. In the top row there are matched pairs where $\Delta E_n$ and $F$ are held, relatively, fixed while $\varepsilon_0$ is shifted (sTKI, orange pair), and where $\Delta E_n$ is allowed to change while $\varepsilon_0$ and $F$ are held, relatively, fixed (trivial KI, blue pair). $r_n$ consistently decreases in proportion to increases in $\Delta E_n$ and displays inconsistent behavior along changes in $\varepsilon_0$ and $F$.}
    \label{fig:Energetics Fitted}
\end{figure*}
From these scans there appears to be an approximate inverse proportionality between $A$ and $\omega$ in the $0.75\leq\omega\leq2.0$ region. This trend breaks however at very low frequency, $\omega<0.75$, and for frequencies of $\omega >2.0$. These findings are suggestive of meltdown being a function of peak electric field, fluence, or energy deposited by the laser pulse, however these cannot yet be separated as at fixed duration, peak field and fluence move together. 

Thus, we perform an extended parameter scan in the $\omega \le3.0$ regime in order to determine the causative influence on Kondo screening meltdown. In particular, we examine changes in the $r_n$ value for the sTKI and trivial KI across a range of peak electric field, $E_0$, fluence, $F$, and per-layer energy deposition values. We do so by adjusting the parameters of the pulse such as amplitude, $A$, cycle count, $N_c$, and carrier frequency, $\omega$, to obtain specific control values of peak field and fluence to compare against each other and against $\Delta E_n(t=t_f)\equiv\Delta E_n$. When performing this comparison on a collection of runs across both the sTKI and trivial KI states (Fig.\ref{fig:Energetics Fitted}) we find that taking $r_n$ as a function of $\Delta E_n$ minimizes the root mean square (RMS) of the residuals across the three fitting functions (see Table.\ref{tab:fitting functions} for definitions) applied. In order to investigate this potential causality we examine the behavior of $r_n$ while holding two of the three variable fixed. By comparing pairs of runs that are matched in these variables (the connected data points in the top and bottom rows of Fig.\ref{fig:Energetics Fitted}) we see that there is a consistent relationship between decreasing $r_n$ and increasing $\Delta E_n$ whereas $E_0$ and $F$ are able to be held fixed or shifted without causal impact on $r_n$. Using the energy deposited into a layer as a classifier of melted or intact leads correct classifications with only 3 exceptions over 1600 instances. This is in contrast to $\varepsilon_0$ and $F$, which misclassify 120 and 107 instances, respectively. Taking these supports, we conclude that Kondo meltdown in any particular layer depends on crossing an energy-deposition threshold $\Delta E_{\text{Melt},n}$. 

\begin{figure}
    \centering
    \includegraphics[width=0.95\columnwidth]{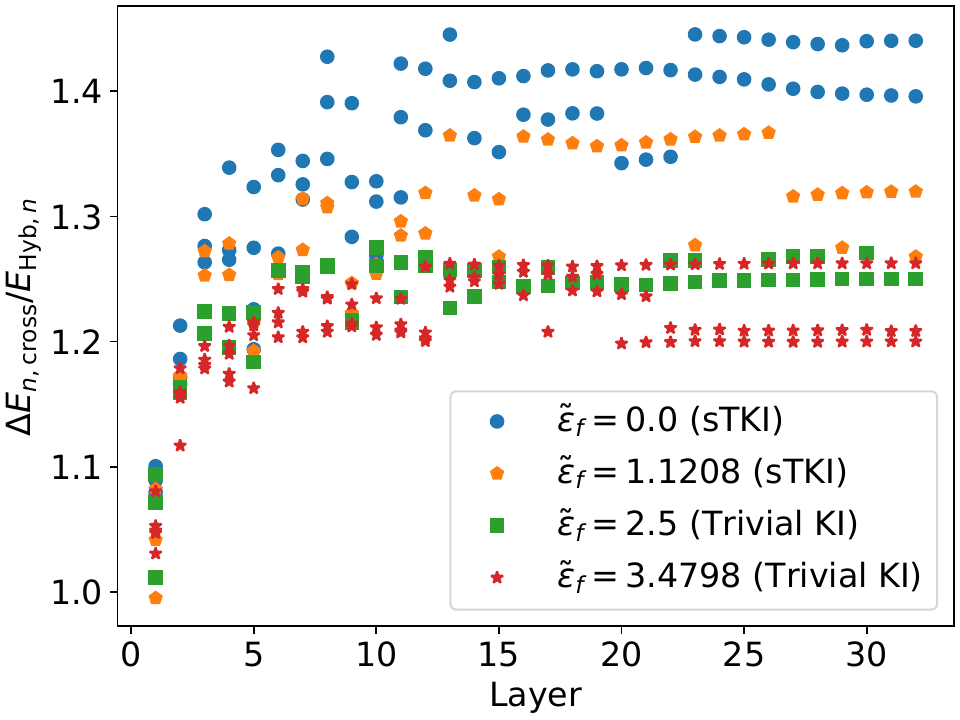}
    \caption{Ratio of the deposited energy in a layer at the point of meltdown and the hybridization energy, $\Delta E_{n, \text{cross}} / E_{\text{Hyb}}$ plotted against the system Layer at fixed carrier frequency and duration for $\tilde\epsilon_f = 0.00 \text{ (sTKI)}, 1.1208  \text{ (sTKI)}, 2.50  \text{ (trivial KI)}, 3.48 \text{ (trivial KI)}$. For each data point here, the $r^*=0.32$ meltdown cut was used, and the $\Delta E_{n, \text{cross}}$ crossing point was determined as the point where the layer crosses below the meltdown threshold and does not rise above at any later time. Plateaus in $\Delta E_{n, \text{cross}} / E_{\text{Hyb}}$ occur across all $\tilde\epsilon_f$ values for the interior layers ($n> 13$). Notably, the height of the plateau varies with $\tilde\epsilon_f$ value.}
    \label{fig:f cuts}
\end{figure}

Moreover, by comparing $\Delta E_n$ to the hybridization energy, $E_{\text{Hyb}}$ we find that in every case where the meltdown threshold, $r^*$, was crossed the layer had $\Delta E_n >E_{\text{Hyb}}$. In fact, by taking the ratio of the deposited energy in a layer specifically at the point where the layer has crossed the meltdown cut and stays below it for the remainder of the run, $\Delta E_n(t=t_{\mathrm{cross}}) \equiv\Delta E_{n, \text{cross}}$, and $E_{\text{Hyb}}$ we see that no meltdown occurs before the layer has absorbed about its hybridization energy. As well, we find that by taking $\Delta E_{n, \text{cross}}/E_{\text{Hyb}}$ for both $\tilde\epsilon_f$'s that we have been discussing and for two additional $\tilde\epsilon_f$ values ($\tilde\epsilon_f = 0.00 \text{ (sTKI)},  3.48 \text{ (trivial KI)})$ plateaus form across the interior layers (Fig.\ref{fig:f cuts}). The height of these plateaus appear to vary with the changing values of $\tilde\epsilon_f$. We examine this difference in plateau heights further in Sect.\ref{Discussion:Non-Topological Nature of Threshold}. These plateaus suggest that at the interior of the slab $E_{\text{Hyb}}$ not only sets a lower limit on the $\Delta E_{n, \text{cross}}$ required for meltdown but that their ratio more precisely determines the specific energy requirements for Kondo screening meltdown. 

We compare our finding that $\Delta E_n$ controls the meltdown with prior work. Ref.~\cite{Zhu2021PRB103} find that a pulse field exceeding a threshold $E_{\mathrm{th}}\approx\Delta^2/4v$ leads to Kondo screening meltdown via Landau--Zener tunneling \cite{Zhu2021PRB103}. Their analysis varies the Kondo coupling under a single pulse, so the effects of the field are not separated from those of the absorbed energy. Our runs at varied pulse length and fixed peak field separate these factors, and favor $\Delta E_n$. Experimentally, the partial dehybridization in the $f$ and $d$ states of the heavy-fermion system YbRh$_2$Si$_2$ is driven by increasing electronic temperature \cite{Leuenberger2018PRB97}, which is consistent with dehybridization being controlled by energy deposition into the electrons. The authors of Ref~\cite{Fauseweh2025}
find that in a metallic Kondo lattice, when heating a state with equilibrium magnetic order, the magnetic order is destroyed before the Kondo screening, whereas when applying a pulse to a state with no magnetic order, the Kondo screening is disturbed at fields weaker than those needed to destroy the magnetic order the pulse induces \cite{Fauseweh2025}. Our model has no magnetic channel with which to test this ordering directly; however, their results raise the possibility that $\Delta E_n$ may not control meltdown in systems where Kondo screening competes with magnetic order.

\subsection{Non-topological nature of the threshold}\label{Discussion:Non-Topological Nature of Threshold}
In this section we discuss the apparent difference in results between the sTKI and trivial KI phases of our system. In Fig.\ref{fig:Surface-First Meltdown} we see that at the same pulse the sTKI phase ($\tilde \epsilon_f = 1.1208$) has a greater amount of melting than the trivial KI phase ($\tilde \epsilon_f = 2.5$). Additionally in Fig.\ref{fig:Energetics Fitted} we see the sTKI phase crossing the meltdown cut at lower $\Delta E_n$ than the trivial KI, and in Fig.\ref{fig:f cuts} we see the sTKI phase possess a plateau notably higher than that of the trivial KI phase in the interior layers. These phenomena all seem to point towards genuine distinction in the energetics between the topological phases. However, when runs at an additional sTKI phase ($\tilde \epsilon_f = 0.0$) and an additional trivial KI phase ($\tilde \epsilon_f = 3.48$) were added, we found that these markers shifted again with the new $\tilde \epsilon_f$ values. Each time the $\tilde \epsilon_f$ values is changed three things in the system change at once: $\tilde \epsilon_f$, $E_{\text{Hyb}}$, and average band gap size. At this stage the analysis we have performed is unable to separate which of parameters is shifting these values, however as there is no abrupt change in behavior across the topological phase transition line, we rule out that topology is the controlling parameter.
\subsection{Experiments and future work}\label{Discussion:Experiments and Future Work}
We propose the following experiment to test the predictions we have made in this paper. Using a Kondo insulator sample such as YbB$_{12}$ or SmB$_6$, one could drive the sample with ultrafast laser pulses of both varying pulse duration at fixed photon energy, and varying photon energy at fixed duration and fluence. Taking pump-probe measurements of the hybridization gap, this would be able to separate the effects of peak field, fluence, and absorbed energy and test our prediction that absorbed energy is what controls the meltdown \cite{Pokharel2021, PhysRevB.92.161108, PhysRevB.97.155119}. 

In this paper we have discussed the energetics of a Kondo insulator model in two unique topological phases under drive by an ultrafast laser pulse. We found that given sufficient energy deposition, the drive is capable of destroying the Kondo screening in either topological phase. We additionally found that this Kondo meltdown occurs at the surface first with a lower energy deposition requirement than that of the interior layers and that the energy deposition threshold appears to move with changes in $\tilde \epsilon_f$ or its confounds. In future investigations, we will include a controlled separation of the confounds $\tilde \epsilon_f$, $E_{\text{Hyb}}$, and average band gap size to determine which of the three may be the determinant of the energy deposition meltdown threshold. As well, we would like to further probe the unique characteristics of the sTKI and trivial KI phases of our system by including next-nearest neighbor hopping in our model as was done in Ref.~\cite{Alexandrov2015} in order to escape the low $n_f$ regime and reach the Kondo limit.
\begin{acknowledgments}
We thank Andreas Bill for valuable discussions. This work was performed in part at Aspen Center for Physics, which is supported by National Science Foundation grant PHY-2210452.
This work was funded through the Cal. State. Long Beach and the Ohio State University Partnership for Education and Research in Topological Materials, a National Science Foundation PREM, under Grant No. 2425133.
We also thank the American Physical Society - Google Bridge program at CSULB for providing additional support.
\end{acknowledgments}
\appendix
\section{Physical Units}\label{Discussion:Undetermined}
In this work we set $\hbar=e=a_0=1$ and measure energy in units of $t_c$, making $A$ have reduced units of $\hbar/(ea_0)$, time have $\hbar/t_c$, and frequency $t_c/\hbar$. As well, a reduced peak field $\mathcal{E}_0$ corresponds to $E_{\text{phys}} = (t_c / e a_0)\,\mathcal{E}_0$. All results are discussed in reduced units here. As well, $t_c$ here is chosen such that the $Z_2$ transition is within an accessible range rather than to fit to any particular material and the dynamics do not include a dissipation channel, so this conversion should be read as an order-of-magnitude placement rather than a quantitative prediction.
\section{Deriving boson equation of motion}\label{Deriving boson equation of motion}
We begin with the auxiliary-boson Lagrangian with added bosonic Berry term \cite{AltlandSimons2010}:
\begin{equation}
    \begin{split}
        L &= \sum_n ib^*_nd_tb_n + \langle \Psi|id_t - H|\Psi\rangle \\
        &- \sum_n \lambda_n(n_f + |b_n|^2 -nQ) \\
    \end{split}
\end{equation}
We then vary with respect to $b^*_n$:
\begin{widetext}
\begin{equation}
    \begin{split}
        \frac{d}{db_n^*}\left[ L \right] &=  \frac{d}{db_n^*}\left[ \sum_n ib^*_nd_tb_n + \langle \Psi|id_t - H|\Psi\rangle - \sum_n \lambda_n(n_f + |b_n|^2 -nQ) \right] \\
    \end{split}
\end{equation}
\end{widetext}
\begin{equation}
    \begin{split}
        &0 = id_tb_n - \frac{d}{db_n^*}\left[\langle \Psi|H|\Psi\rangle \right] - \lambda_nb_n \\
        &\rightarrow \frac{d}{db_n^*}\left[\langle \Psi|H|\Psi\rangle \right] \\
        &=\frac{d\langle\Psi|}{db_n^*}|H|\Psi\rangle + \langle\Psi|H\frac{d|\Psi\rangle}{db_n^*} + \langle \Psi|\frac{dH}{db_n^*}|\Psi\rangle \\
        &\rightarrow \frac{d\langle\Psi|}{db_n^*} = \frac{d|\Psi\rangle}{db_n^*} = 0 \\
        &\text{(The states are independent by construction)}\\
        &\rightarrow \frac{d}{db_n^*}\left[\langle \Psi|H|\Psi\rangle \right] = \langle \Psi|\frac{dH}{db_n^*}|\Psi\rangle  = \langle \frac{dH}{db^*_n}\rangle\\
        &\rightarrow 0 = id_tb_n - \langle \frac{dH}{db^*_n}\rangle - \lambda_nb_n
    \end{split}
\end{equation}
So that we have:
\begin{equation}
    \begin{split}
        &id_tb_n = \lambda_n b_n + \Phi_n \qquad \qquad \text{where: }\Phi_n = \langle \frac{dH}{db^*_n}\rangle \\
    \end{split}
\end{equation}
Note: $\frac{d}{db_n^*}[n_f] = 0$ above as $n_f$ is a $\Psi$ functional, held fixed here. \\
Then impose  radial gauge ($b\in \mathbb{R}_{\geq 0}$ \cite{readnewns1983}) and solve for $\lambda_n$ and $d_tb_n$:
\begin{equation}
    \begin{split}
        id_tb_n &= \lambda_n b_n + \Phi_n \quad\rightarrow\quad \Phi_n = -\lambda_n b_n + id_tb_n\\
        \rightarrow \operatorname{Re}{(\Phi)} &= -\lambda_n b_n \quad\rightarrow\quad \lambda_n = -\frac{\operatorname{Re}{(\Phi_n)}}{b_n} = -\operatorname{Re}{(\frac{\Phi_n}{b_n})}\\
        \& \\
        \rightarrow \operatorname{Im}{(\Phi_n)} &= + d_tb_n\\
    \end{split}
\end{equation}
Giving us:
\begin{equation}
    \lambda_n = -\operatorname{Re}{(\frac{\Phi_n}{b_n})} \qquad\&\qquad d_tb_n = +\operatorname{Im}{(\Phi_n)}
\end{equation}
\section{Pinning boson equation of motion sign}\label{Pinning boson EOM sign}
We pin the appropriate sign of the derived equations of motion \eqref{separated boson/lambda EOMs} by verifying that each Hamiltonian sub-block containing $b_n^*$ independently validates the constraint $d_t(n_{f,n} +b_n^2) = 0$. \\
Taking from the super-diagonal of the Hamiltonian the relevant $4\times4$ sub-blocks are:
\begin{widetext}
\begin{equation}
    \begin{split}
        [H_{01}^{(n, n+1)}]^\dagger &= \begin{pmatrix}
            -t_c\mathbf{1} & \frac{i}{2}b^*_{n}Va_3\sigma_z \\
            \frac{i}{2}b_{n+1}Va_3\sigma_z & -b_{n+1}b^*_nt_f\mathbf{1}
        \end{pmatrix} \\[10pt]
        H_{01}^{(n-1, n)} &= \begin{pmatrix}
            -t_c\mathbf{1} & -\frac{i}{2}b^*_{n}Va_3\sigma_z \\
            -\frac{i}{2}b_{n-1}Va_3\sigma_z & -b^*_{n}b_{n-1}t_f\mathbf{1}
        \end{pmatrix} \\[10pt]
        \mathcal{H}_{\text{MF}}^n(\mathbf{k}_\parallel) &= \begin{pmatrix} (\epsilon_c(\mathbf{k}_\parallel) - \mu)\mathbf{1} & b_n^* V_{\text{tot}}(\mathbf{k}_\parallel) \\ b_n\, V_{\text{tot}}^{\dagger}(\mathbf{k}_\parallel) & (|b_n|^2 \epsilon_f(\mathbf{k}_\parallel) + \tilde\epsilon_f + \lambda_n - \mu)\mathbf{1} \end{pmatrix} \\
    \end{split}
\end{equation}
\end{widetext}
We act $\partial/\partial b_n^*$ on each relevant $2\times2$ channel:
\begin{equation}
    \begin{split}
        \frac{\partial}{\partial b_n^*}[\frac{i}{2}b^*_{n}Va_3\sigma_z] &=  \frac{i}{2}Va_3\sigma_z\\
    \end{split}
\end{equation}
\begin{equation}
    \begin{split}
        \frac{\partial}{\partial b_n^*}[ -b_{n+1}b^*_nt_f\mathbf{1}] &=   -b_{n+1}t_f\mathbf{1}\\
    \end{split}
\end{equation}
\begin{equation}
    \begin{split}
        \frac{\partial}{\partial b_n^*}[-\frac{i}{2}b^*_{n}Va_3\sigma_z] &=  -\frac{i}{2}Va_3\sigma_z\\
    \end{split}
\end{equation}
\begin{equation}
    \begin{split}
        \frac{\partial}{\partial b_n^*}[-b^*_{n}b_{n-1}t_f\mathbf{1}] &=  -b_{n-1}t_f\mathbf{1}\\
    \end{split}
\end{equation}
\begin{equation}
    \begin{split}
        \frac{\partial}{\partial b_n^*}[b_n^* V_{\text{tot}}(\mathbf{k}_\parallel)] &=  V_{\text{tot}}(\mathbf{k}_\parallel)\\
    \end{split}
\end{equation}
\begin{equation}
    \begin{split}
        \frac{\partial}{\partial b_n^*}[(|b_n|^2 \epsilon_f(\mathbf{k}_\parallel) + \tilde\epsilon_f + \lambda_n - \mu)\mathbf{1}] &=  b_n \epsilon_f(\mathbf{k}_\parallel)\mathbf{1}\\
    \end{split}
\end{equation}
Each of these, paired with their Hermitian conjugates, can now act as their own channel specific $H_{\alpha n}$ for evaluating $\Phi_{\alpha n}$ per its definition as $\Phi_{\alpha n} \equiv \langle\frac{\partial H_{\alpha n}}{\partial b_n^*} \rangle$. Working in the Schr{\"o}dinger picture, first define the f-orbital projection operator, $P_{f, n}$:
\begin{equation}
    P_{f,n} = \sum_\sigma |f_{n\sigma}\rangle\langle f_{n\sigma}|
\end{equation}
Apply it to our density matrix $\rho$: 
\begin{equation}
    \begin{split}
        \rho P_{f,n} &= (\sum_{j} p_j|\Psi_j\rangle\langle\Psi_j|)(\sum_\sigma |f_{n\sigma}\rangle\langle f_{n\sigma}|) \\
        &=  \sum_{j} \sum_\sigma p_j\langle\Psi_j|f_{n\sigma}\rangle |\Psi_j\rangle \langle f_{n\sigma}| \\
    \end{split}
\end{equation}
and take the trace to obtain $n_{f,n}$:
\begin{equation}
    \begin{split}
        \rightarrow \text{tr}(\rho P_{f,n})&= \sum_{j} \sum_\sigma p_j\langle\Psi_j|f_{n\sigma}\rangle \text{tr}(|\Psi_j\rangle \langle f_{n\sigma}|) \\
        &= \sum_{j} \sum_\sigma p_j\langle\Psi_j|f_{n\sigma}\rangle \langle f_{n\sigma}|\Psi_j\rangle \\
        &= \sum_{j} \sum_\sigma p_j|\langle\Psi_j|f_{n\sigma}\rangle|^2 \\
        &=  \sum_\sigma \langle\hat{f}^\dagger_{n\sigma}\hat{f}_{n\sigma}\rangle = n_{f,n}
    \end{split}
\end{equation}
We can then find its equation of motion by substituting in for the projector trace form:
\begin{equation}
    \begin{split}
        i\frac{\partial n_{f,n}}{\partial t} &= i\frac{\partial \text{tr}(\rho P_{f,n})}{\partial t} = i \text{tr}(\frac{\partial[\rho P_{f,n}]}{\partial t}) = i \text{tr}(\frac{\partial \rho}{\partial t}P_{f,n}) \\
        &\text{($\partial_t P_{f,n} = 0$, Schr{\"o}dinger picture)} \\[8pt]
        &= i \text{tr}(-i[H, \rho]P_{f,n}) \\
        &=  \text{tr}(H\rho P_{f,n} - \rho H P_{f,n}) \\
        &= \text{tr}(H\rho P_{f,n}) - \text{tr}(\rho H P_{f,n}) \\
        &= \text{tr}(\rho P_{f,n} H) - \text{tr}(\rho H P_{f,n}) \\
        &= \text{tr}(\rho P_{f,n} H - \rho H P_{f,n}) \\
        &= \text{tr}(\rho [P_{f,n}, H])
    \end{split}\label{EOM projector trace form}
\end{equation}
To address the commutator $[P_{f,n}, H]$, we first establish for each $H_{\alpha n}$ channel the notation:
\begin{equation}
    H_{\alpha n} = \beta\sum_{\sigma} |\chi\rangle\langle f_{n\sigma}| + H.C.
\end{equation}
where $|\chi\rangle$ represents the other state in the relevant channel and $\beta$ represents the remaining terms, with exception to the in-plane $f$-hopping term which is handled separately as:
\begin{equation}
    H_{f,\parallel} = |b_n|^2\epsilon_f(\mathbf{k_\parallel})P_{nf}
\end{equation}
We can then express $H$ as:
\begin{equation}
    H = \sum_\alpha H_{\alpha n} + H_{f,\parallel}
\end{equation}
And evaluate the commutator as:
\begin{equation}
    \begin{split}
        [P_{f,n}, H] &= [P_{f,n}, \sum_\alpha H_{\alpha n} + H_{f,\parallel}] \\
        &= \sum_\alpha[P_{f,n},  H_{\alpha n}] + [P_{f,n}, H_{f,\parallel}] \\
    \end{split}
\end{equation}
Note the identities:
\begin{equation}
    \begin{split}
    &PH_{\alpha n} = (\sum_\sigma |f_{n\sigma}\rangle\langle f_{n\sigma}|)(\beta\sum_{\sigma'} |\chi\rangle\langle f_{n\sigma'}| + H.C.) \\
    &= \beta\sum_{\sigma\sigma'} |f_{n\sigma}\rangle\langle f_{n\sigma}|\chi\rangle\langle f_{n\sigma'}| \\
    &\quad+ \beta^*\sum_{\sigma\sigma'} |f_{n\sigma}\rangle\langle f_{n\sigma}|f_{n\sigma'}\rangle\langle \chi| \\
    &=  \beta^*\sum_{\sigma} |f_{n\sigma}\rangle\langle \chi|\\
    &H_{\alpha n}P = (\beta\sum_{\sigma'} |\chi\rangle\langle f_{n\sigma'}| + H.C.)(\sum_\sigma |f_{n\sigma}\rangle\langle f_{n\sigma}|) \\
    &= \beta\sum_{\sigma} |\chi\rangle\langle f_{n\sigma}|
    \end{split}
\end{equation}
Thus:
\begin{equation}
    \begin{split}
        &[P_{f,n}, H] = \sum_\alpha[P_{f,n},  H_{\alpha n}] + [P_{f,n}, H_{f,\parallel}] \\
        &= \sum_\alpha (P_{f,n}H_{\alpha n} - H_{\alpha n}P_{f,n}) \\
        &\quad+ |b_n|^2\epsilon_f(\mathbf{k_\parallel})[P_{f,n}, P_{f,n}] \\
        &= \sum_\alpha (\beta^*\sum_{\sigma} |f_{n\sigma}\rangle\langle \chi| - \beta\sum_{\sigma} |\chi\rangle\langle f_{n\sigma}|) \\
        &= -2i\operatorname{Im}(\sum_\alpha \beta\sum_{\sigma} |\chi\rangle\langle f_{n\sigma}|)\\
        &=-2\sum_{\alpha}i\operatorname{Im}(\sum_\sigma \beta |\chi\rangle\langle f_{n\sigma}|) \\
    \end{split}
\end{equation}
Thus for each channel the commutator evaluates to $-2\sum_{\alpha}i\operatorname{Im}(\sum_\sigma \beta |\chi\rangle\langle f_{n\sigma}|)$, except for the in-plane f-hopping channel whose commutator evaluates to $0$. Resuming our evaluation of \eqref{EOM projector trace form} we have:
\begin{equation}
    \begin{split}
        i\frac{\partial n_{f,n}}{\partial t} &= \operatorname{tr}(\rho [P_{f,n}, H]) \\
        &= -2\operatorname{tr}(\rho \sum_{\alpha}i\operatorname{Im}(\sum_\sigma \beta |\chi\rangle\langle f_{n\sigma}|)) \\
        &= -2\sum_\alpha \operatorname{tr}(\rho i\operatorname{Im}(\sum_\sigma \beta |\chi\rangle\langle f_{n\sigma}|))
    \end{split}
\end{equation}
We now define:
\begin{equation}
    D_{\alpha n} \equiv \frac{\partial H_{\alpha n}}{\partial b_n^*} 
\end{equation}
such that
\begin{equation}
    \langle D_{\alpha n} \rangle = \langle \frac{\partial H_{\alpha n}}{\partial b_n^*} \rangle = \operatorname{tr}(\rho \frac{\partial H_{\alpha n}}{\partial b_n^*} )
\end{equation}
Then each channel can be expressed as:
\begin{equation}
    \begin{split}
            &H_{\alpha n} = b_n^*D_{\alpha n} + b_nD_{\alpha n}^\dagger \\[6pt]
            &b_n^*D_{\alpha n} = \sum_\sigma \beta |\chi\rangle\langle f_{n\sigma}|
    \end{split}
\end{equation}
since the derivative strips explicitly that factor, $b_n^*$. Notably however, we have:
\begin{equation}
    \Phi_{\alpha n} = \langle\frac{\partial H_{\alpha n}}{\partial b_n^*} \rangle
\end{equation}
So we can write:
\begin{equation}
    \begin{split}
        i\frac{\partial n_{f,n}}{\partial t}  &= -2\sum_\alpha \operatorname{tr}(\rho i\operatorname{Im}(\sum_\sigma \beta |\chi\rangle\langle f_{n\sigma}|)) \\
        &= -2\sum_\alpha \operatorname{tr}(\rho i\operatorname{Im}(b_n^*D_{\alpha n})) \\
    \end{split}
\end{equation}
Then separating out each channel $\alpha$ and imposing radial gauge, $b_n = b_n^* \in \mathbb{R}$ \\
\begin{equation}
    \begin{split}
        i\frac{\partial n_{f,n}^{(\alpha )}}{\partial t}  &= -2\operatorname{tr}(\rho i\operatorname{Im}(b_nD_{\alpha n})) \\
        &= -2b_ni\operatorname{tr}(\rho \operatorname{Im}(D_{\alpha n})) \\
        &= -2b_ni\operatorname{Im}(\operatorname{tr}(\rho D_{\alpha n}))\\[8pt]
        i\frac{\partial n_{f,n}^{(\alpha )}}{\partial t}  &= -2b_ni\operatorname{Im}(\Phi_{\alpha n})
    \end{split}\label{dnf/dt}
\end{equation}
Pairing this with the boson EOM:
\begin{equation}
    \frac{\partial b_n^{(\alpha)}}{\partial t} = \operatorname{Im}(\Phi)
\end{equation}
We find:
\begin{equation}
    \begin{split}
        \frac{\partial b_n^2}{\partial t} = 2b_n\operatorname{Im}(\Phi)
    \end{split}
\end{equation}
and adding this to \eqref{dnf/dt}, we show:
\begin{equation}
    \frac{\partial}{\partial t}(n_{f,n} + b_n^2)_\alpha = 0
\end{equation}
for arbitrary channel, including the in-plane f-hopping channel whose trace went to zero. This is because by the per-channel definition of $\Phi_{\alpha n}$ we have:
\begin{equation}
    \begin{split}
        \Phi_{\alpha n} &= \langle\frac{\partial H_{\alpha n}}{\partial b_n^*} \rangle \\
        \rightarrow \Phi_{f, \parallel} &= \langle\frac{\partial H_{f, \parallel}}{\partial b_n^*} \rangle = \operatorname{tr}(\rho \frac{\partial H_{f, \parallel}}{\partial b_n^*}) \\
        &= \operatorname{tr}(\rho b_n\epsilon_f(\mathbf{k_\parallel})P_{nf}) \\
        &= b_n\epsilon_f(\mathbf{k_\parallel})\operatorname{tr}(\rho P_{nf}) = b_n\epsilon_f(\mathbf{k_\parallel})n_{n,f} \in \mathbb{R} \\
    \end{split}
\end{equation}
And so the constraint is trivially satisfied as:
\begin{equation}
    \begin{split}
        \frac{\partial b_n^2}{\partial t} &= 2b_n\operatorname{Im}(\Phi_{f, \parallel}) = 0 \\
        \frac{\partial n_{f,n}^{(f, \parallel)}}{\partial t} &= -i\operatorname{tr}(\rho [P_{f,n}, H_{f, \parallel}]) = 0 \\
    \end{split}
\end{equation}
This completes the pinning of the boson EOM sign as only $\frac{\partial b_n^{(\alpha)}}{\partial t} = +\operatorname{Im}(\Phi)$ satisfies the constraint. \\
\section{Heun scheme propagation}\label{Appendix: Heun Scheme Propagation}
At each time-step we implement the following Heun scheme. First, we apply the first-order process of the Euler method \cite{butcher2003numerical} to approximate the next mid-step and full-step values of $b_n$ and the mid-step of $\lambda_n$ from \eqref{separated boson/lambda EOMs}. 
\begin{equation}
    b_{n}(t_{s} + \frac{\Delta t}{2}) \approx b_n(t_s) + \frac{\Delta t}{2}\operatorname{Im}(\Phi_n(t_s)) \equiv b_{n}^{(mid)} 
\end{equation}
\begin{equation}
    \lambda_n(t_{s} + \frac{\Delta t}{2}) \approx -\frac{\operatorname{Re}(\Phi_n(t_s))}{b_{n}^{(mid)} } \equiv \lambda_{n}^{(mid)}
\end{equation}
\begin{equation}
    \begin{split}
        b_n^{(pred)}(t_s + \Delta t) = b_n(t_s) + \Delta t\operatorname{Im}(\Phi_n(t_s))& \\[8pt]
        \text{(Full-step approximation)}& \\[10pt]
    \end{split}
\end{equation}
We take these alongside the midpoint Hamiltonian, 
\begin{equation}
    \begin{split}
            &H_{\mathbf{k}}(t_{s} + \frac{\Delta t}{2}) \approx H_{\mathbf{k}}^{(mid)}\\
            &\quad\equiv H\left(\mathbf{k}_\parallel-\mathbf{A}_{\parallel}(t_{s} + \frac{\Delta t}{2}); \quad \mathbf{b}^{(mid)}, \bm{\lambda}^{(mid)},\mu \right)
    \end{split}
\end{equation} 
to then construct our propagator, $U_\mathbf{k}(t_s+\Delta t, t_s)$, where $\Delta t$ is one full time-step \cite{blanes2009magnus}. 
\begin{equation}
    \begin{split}    
    &U_\mathbf{k}(t_s+\Delta t, t_s) \approx \exp\left[-iH_{\mathbf{k}}^{(mid)}\Delta t\right] \\
    &\qquad=V_\mathbf{k}^{(mid)}\exp\left[-iE_\mathbf{k}^{(mid)}\Delta t\right]V_\mathbf{k}^{{(mid)} \dagger}
    \end{split}
\end{equation}
where $V_\mathbf{k}^{{(mid)}}$ is the unitary eigenvector matrix of $H_\mathbf{k}^{(mid)}$ and $E_\mathbf{k}^{(mid)}$ is the diagonal matrix of its eigenvalues. In practice, due to the computational costs of diagonalizing $H^{(mid)}_\mathbf{k}$, we apply $U_\mathbf{k}$ to the occupied states without diagonalizing $H^{(mid)}_\mathbf{k}$. Instead, we employ a Taylor series of $\exp[-i(H^{(mid)}_\mathbf{k}-c_\mathbf{k})\Delta t]$ about the center $c_\mathbf{k}$ of its Gershgorin interval and truncate below double-precision round-off \cite{Gerschgorin1931, MolerVanLoan2003}. On a control run, this produced results that differed from the exact diagonalization only by a maximum of \FastDr{} in $r_n$, with the next largest difference being $2.0 \times 10^{-12}$ (Table~\ref{tab:valid}). We then take the propagated wavefunctions and construct the propagated density matrix $\rho_\mathbf{k}(t_s +\Delta t)$ (notably, with frozen occupation, $f^{(0)}_{a\mathbf{k}} = \Theta(-E_{a\mathbf{k}}(t_0))$):
\begin{equation}
    \begin{split}
        &\rho_\mathbf{k}(t_s +\Delta t) \\[6pt]
        &= \sum_{a} f^{(0)}_{a\mathbf{k}}|\psi_{a \mathbf{k}}(t_s+\Delta t) \rangle \langle \psi_{a \mathbf{k}}(t_s+\Delta t) | 
    \end{split}
\end{equation}
We then take this propagated density matrix and the approximated $b_n(t_s + \Delta t) = b_n^{(pred)}$ to calculate the next step of $\Phi_n$ which allows us to then use the second-order Heun's method \cite{suli2003introduction} to correct our approximation of $b_n(t_s + \Delta t)$ and calculate $\lambda_n(t_s + \Delta t)$:
\begin{equation}
    \begin{split}
        b_n(t_s +& \Delta t) = b_n(t_s) + \frac{\Delta t}{2}\\[8pt]
        &\times\left[\operatorname{Im}(\Phi_n(t_s)) + \operatorname{Im}(\Phi^{(pred)}_n(t_s + \Delta t))\right]
    \end{split}
\end{equation}
\begin{equation}
    \lambda_n(t_s + \Delta t) = -\frac{\operatorname{Re}(\Phi^{(pred)}_n(t_s + \Delta t))}{b_n(t_s + \Delta t)} \qquad\quad
\end{equation}
where,
\begin{equation}
    \begin{split}
        &\Phi^{(pred)}_n(t_s + \Delta t) = \frac{1}{N_k}\sum_\mathbf{k} \phi^{(pred)}_{n\mathbf{k}}(t_s + \Delta t) \\
        &\text{with} \\[6pt]
        &\phi^{(pred)}_{n\mathbf{k}}(t_s + \Delta t) \\[6pt]
        &\quad= \operatorname{tr}\left(\rho_\mathbf{k}(t_s + \Delta t) \frac{\partial H_\mathbf{k}(t_s + \Delta t;\mathbf{b})}{\partial b_n^*}\bigg|_{\mathbf{b}=\mathbf{b}^{(pred)}}\right). \\
    \end{split}
\end{equation}
This process is iterated upon at each timestep to propagate the system forward under the applied pulse with frozen occupations. We additionally note that this boson propagation is only conditionally stable over long free-field ($A=0$) evolution (see Table.~\ref{tab:valid}), and that run lengths are chosen with this limitation in mind. 
\section{Current operator derivations}\label{Appendix: Current Operator Derivations}
\subsection{Lattice continuity equation}
To begin we start with Eqs \eqref{Hslab(t) diagonal} and \eqref{Hslab(t) off-diagonal} to form:
\begin{equation}
    \begin{split}
       \hat{H}^{slab}_{\text{MF}}&(\mathbf{k}_\parallel, t)  \\
       &= \sum_{n=1}^{N_z-1} (\Psi^\dagger_{k_\parallel, n}(e^{-iA_z(t)}H_{01}^{n, n+1})\Psi_{k_\parallel, n+1} + H.C. ) \\
       &+ \sum_{n=1}^{N_z} \Psi^\dagger_{k_\parallel, n}\mathcal{H}^n_{\text{MF}}(\mathbf{k}_\parallel - A_\parallel(t))\Psi_{k_\parallel,n} \\[10pt]
    \end{split}
\end{equation}
And note that for the in-plane piece $\sum_{n=1}^{N_z} \Psi^\dagger_{k_\parallel, n}\mathcal{H}^n_{\text{MF}}(\mathbf{k}_\parallel - A_\parallel(t))\Psi_{k_\parallel,n}$, $\mathbf{k}$ is still a good quantum number and we can in principle take the current operator via the k derivative. \\
\begin{equation}
    \mathbf{\hat{J}}_{\alpha} = e\sum_{\mathbf{k}_\parallel}\sum_{n=1}^{N_z}\Psi^\dagger_{k_\parallel, n}\frac{1}{\hbar}\left[\frac{d\mathcal{H}^n_{\text{MF}}}{d\mathbf{k}_\alpha}\right]_{\mathbf{k}_\parallel - A_\parallel(t)}\Psi_{k_\parallel,n}
\end{equation}
where $\alpha = x,y$ and
\begin{equation}
    \frac{d\mathcal{H}^n_{\text{MF}}}{d\mathbf{k}_\alpha}=\begin{pmatrix} 
            2t_c\sin{(k_\alpha)}\mathbf{1} & b_nVa_\alpha \cos{(k_\alpha)}\sigma_\alpha \\ 
            b_nVa_\alpha \cos{(k_\alpha)}\sigma_\alpha & 2b_n^2t_f\sin{(k_\alpha)}\mathbf{1}
        \end{pmatrix}.
\end{equation}
That leaves us with the inter-plane piece $\sum_{n=1}^{N_z-1} (\Psi^\dagger_{k_\parallel, n}(e^{-iA_z(t)}H_{01}^{n, n+1})\Psi_{k_\parallel, n+1} + H.C. )$. To find the inter-plane current operator $\mathbf{\hat{J}}_z$  we first determine number current $\mathbf{\hat{j}}_z$ by employing the continuity equation \cite{RevModPhys.93.025003} with $\hat{N}_n$, the layer-projected number operator\footnote{The $\mathbf{div}$ referred to here is a discrete/lattice divergence, not continuum.}.
\begin{equation}
    \hat{N}_{\mathbf{k}_\parallel, n} = \Psi_{\mathbf{k}_\parallel, n}^\dagger\Psi_{\mathbf{k}_\parallel, n}
\end{equation}
\begin{equation}
    \frac{d\hat{N}_{\mathbf{k}_\parallel, n}}{dt} + \mathbf{div}(\mathbf{\hat{j}}_{\mathbf{k}_\parallel, n, z}) = 0
\end{equation}
where we use Heisenberg's Equation of motion to determine the time derivative of $\hat{N}_n$ via its commutator with the Hamiltonian:
\begin{equation}
    \begin{split}
        \frac{d \hat{N}_{\mathbf{k}_\parallel, n}}{dt} = \frac{i}{\hbar}[\hat{H}^{slab}_{\text{MF}}(\mathbf{k}_\parallel, t), \hat{N}_{\mathbf{k}_\parallel, n}] 
    \end{split}
\end{equation}
Notably, this expression contains both the in-plane and inter-plane pieces in the Hamiltonian. However, due to $\hat{N}_n$ tracking charge per-layer, we will see the in-plane piece vanish. 
\begin{widetext}
\begin{equation}
    \begin{split}
        \frac{d \hat{N}_{\mathbf{k}_\parallel, n}}{dt} &=\frac{i}{\hbar}[\sum_{n'=1}^{N_z-1} (\Psi^\dagger_{k_\parallel, n'}(H_{01}^{n', n'+1}(t))\Psi_{k_\parallel, n'+1} + H.C. ), \hat{N}_{\mathbf{k}_\parallel, n}] + \frac{i}{\hbar}[\sum_{n'=1}^{N_z} \Psi^\dagger_{k_\parallel, n'}\mathcal{H}^{n'}_{\text{MF}}(\mathbf{k}_\parallel - A_\parallel(t))\Psi_{k_\parallel,n'}, \hat{N}_{\mathbf{k}_\parallel, n}] \\[10pt]
    \end{split}
\end{equation}
Where we define $H_{01}^{n', n'+1}(t) \equiv e^{-iA_z(t)}H_{01}^{n', n'+1}$. Examining first the inter-plane commutator, the elements with $n'+1 \neq n$ and $n' \neq n$ commute with $\hat{N}_{\mathbf{k}_\parallel, n}$. So that:
\begin{equation}
    \begin{split}
        &\frac{d \hat{N}_{\mathbf{k}_\parallel, n}}{dt} =\frac{i}{\hbar}[(\Psi^\dagger_{k_\parallel, n}(H_{01}^{n, n+1}(t))\Psi_{k_\parallel, n+1} + H.C. ), \hat{N}_{\mathbf{k}_\parallel, n}] + \frac{i}{\hbar}[(\Psi^\dagger_{k_\parallel, n-1}(H_{01}^{n-1, n}(t))\Psi_{k_\parallel, n} + H.C. ), \hat{N}_{\mathbf{k}_\parallel, n}] + ...\\
        &= \frac{i}{\hbar} \bigg( [(\Psi^\dagger_{k_\parallel, n}(H_{01}^{n, n+1}(t))\Psi_{k_\parallel, n+1} + H.C. ), \Psi_{\mathbf{k}_\parallel, n}^\dagger\Psi_{\mathbf{k}_\parallel, n}] + [(\Psi^\dagger_{k_\parallel, n-1}(H_{01}^{n-1, n}(t))\Psi_{k_\parallel, n} + H.C. ), \Psi_{\mathbf{k}_\parallel, n}^\dagger\Psi_{\mathbf{k}_\parallel, n}] \bigg) \\ &+ ...
    \end{split}
\end{equation}
Similarly, for the in-plane commutator, the elements with $n' \ne n$ commute with $\hat{N}_{\mathbf{k}_\parallel, n}$:
\begin{equation}
    \begin{split}
        &[\sum_{n'=1}^{N_z} \Psi^\dagger_{k_\parallel, n'}\mathcal{H}^{n'}_{\text{MF}}(\mathbf{k}_\parallel - A_\parallel(t))\Psi_{k_\parallel,n'}, \hat{N}_{\mathbf{k}_\parallel, n}] = [\Psi^\dagger_{k_\parallel, n}\mathcal{H}^{n}_{\text{MF}}(\mathbf{k}_\parallel - A_\parallel(t))\Psi_{k_\parallel,n}, \hat{N}_{\mathbf{k}_\parallel, n}]
    \end{split}
\end{equation}
To evaluate each of these explicitly let us first recall that for the fermion operators we have the anti-commutation relations:
\begin{equation}
    \{\Psi^\dagger_\alpha, \Psi^\dagger_\beta\} = 0 \quad;  \quad \{\Psi_\alpha, \Psi_\beta\}=0\quad ; \quad \{\Psi_\alpha, \Psi^\dagger_\beta\} = \delta_{\alpha\beta}
\end{equation}
From these we can show:
\begin{equation}
    \begin{split}
        \{\Psi_b, \Psi^\dagger_c\} &= \delta_{bc} = \Psi_b\Psi^\dagger_c + \Psi^\dagger_c\Psi_b\\
        \delta_{bc}\Psi^\dagger_a \Psi_d &= (\Psi_b\Psi^\dagger_c + \Psi^\dagger_c\Psi_b)\Psi^\dagger_a \Psi_d\\
        \delta_{bc}\Psi^\dagger_a \Psi_d - \delta_{ad}\Psi^\dagger_c \Psi_b &= (\Psi_b\Psi^\dagger_c + \Psi^\dagger_c\Psi_b)\Psi^\dagger_a \Psi_d - (\Psi_d\Psi^\dagger_a + \Psi^\dagger_a\Psi_d)\Psi^\dagger_c \Psi_b\\
        ... &= \Psi_b\Psi^\dagger_c\Psi^\dagger_a \Psi_d + \Psi^\dagger_c\Psi_b\Psi^\dagger_a \Psi_d - \Psi_d\Psi^\dagger_a\Psi^\dagger_c \Psi_b - \Psi^\dagger_a\Psi_d\Psi^\dagger_c \Psi_b\\
        ... &= -\Psi_b(\Psi^\dagger_a\Psi^\dagger_c)\Psi_d + \Psi^\dagger_c(\delta_{ab}-\Psi^\dagger_a\Psi_b) \Psi_d + \Psi_d(\Psi^\dagger_c\Psi^\dagger_a) \Psi_b - \Psi^\dagger_a\Psi_d\Psi^\dagger_c \Psi_b\\
        ... &=-(\delta_{ab} - \Psi^\dagger_a\Psi_b)\Psi^\dagger_c\Psi_d +\Psi^\dagger_c(\delta_{ab}-\Psi^\dagger_a\Psi_b) \Psi_d \\
        &+ (\delta_{cd} - \Psi^\dagger_c\Psi_d)\Psi^\dagger_a\Psi_b - \Psi^\dagger_a\Psi_d\Psi^\dagger_c \Psi_b \\
        ... &= \Psi^\dagger_a\Psi_b\Psi^\dagger_c\Psi_d - \Psi^\dagger_c\Psi^\dagger_a\Psi_b\Psi_d + (\delta_{cd} - \Psi^\dagger_c\Psi_d)\Psi^\dagger_a\Psi_b - \Psi^\dagger_a(\delta_{cd} - \Psi^\dagger_c\Psi_d) \Psi_b \\
        ... &= \Psi^\dagger_a\Psi_b\Psi^\dagger_c\Psi_d - \Psi^\dagger_c\Psi^\dagger_a\Psi_b\Psi_d - \Psi^\dagger_c\Psi_d\Psi^\dagger_a\Psi_b + \Psi^\dagger_a \Psi^\dagger_c\Psi_d\Psi_b \\
        ... &= \Psi^\dagger_a\Psi_b\Psi^\dagger_c \Psi_d - \Psi^\dagger_c\Psi^\dagger_a\Psi_b\Psi_d - \Psi^\dagger_c\Psi_d\Psi^\dagger_a \Psi_b + \Psi^\dagger_c\Psi^\dagger_a\Psi_b\Psi_d\\
        \delta_{bc}\Psi^\dagger_a \Psi_d - \delta_{ad}\Psi^\dagger_c \Psi_b &= [\Psi^\dagger_a \Psi_b, \Psi^\dagger_c \Psi_d] + 0 \\[10pt]
        \rightarrow[\Psi^\dagger_a \Psi_b, \Psi^\dagger_c \Psi_d] &= \delta_{bc}\Psi^\dagger_a \Psi_d - \delta_{ad}\Psi^\dagger_c \Psi_b
    \end{split}
\end{equation}
Where we used the anti-commutator relations for fermions to commute terms throughout. Now we can address each term in our commutator:
\begin{equation}
    \begin{split}
        [\Psi^\dagger_{k_\parallel, n}&(H_{01}^{n, n+1}(t))\Psi_{k_\parallel, n+1}, \Psi_{\mathbf{k}_\parallel, n}^\dagger\Psi_{\mathbf{k}_\parallel, n}] =\sum_{i,j}(H_{01}^{n, n+1}(t))_{ij}[\psi^\dagger_{k_\parallel, n,i}\psi_{k_\parallel, n+1,j}, \psi_{\mathbf{k}_\parallel, n}^\dagger\psi_{\mathbf{k}_\parallel, n}]\\
        &=\sum_{i,j}(H_{01}^{n, n+1}(t))_{ij}\big(\delta_{({k_\parallel, n+1,j})({\mathbf{k}_\parallel, n})}\psi^\dagger_{k_\parallel, n,i} \psi_{\mathbf{k}_\parallel, n} - \delta_{({k_\parallel, n,i})({\mathbf{k}_\parallel, n})}\psi^\dagger_{\mathbf{k}_\parallel, n} \psi_{k_\parallel, n+1,j}\big)\\
        &=\sum_{i,j}(H_{01}^{n, n+1}(t))_{ij}\big(0 - \delta_{({k_\parallel, n,i})({\mathbf{k}_\parallel, n})}\psi^\dagger_{\mathbf{k}_\parallel, n} \psi_{k_\parallel, n+1,j}\big)\\
        &=-\sum_{i,j}(H_{01}^{n, n+1}(t))_{ij}\big(\delta_{({k_\parallel, n,i})({\mathbf{k}_\parallel, n})}\psi^\dagger_{\mathbf{k}_\parallel, n} \psi_{k_\parallel, n+1,j}\big)\\
        &=-\delta_{({k_\parallel, n})({\mathbf{k}_\parallel, n})}\Psi^\dagger_{k_\parallel, n}(H_{01}^{n, n+1}(t))\Psi_{k_\parallel, n+1} =-\Psi^\dagger_{k_\parallel, n}(H_{01}^{n, n+1}(t))\Psi_{k_\parallel, n+1} \\
    \end{split}
\end{equation}
Continuing in this fashion:
\begin{equation}
    \begin{split}
        [\Psi^\dagger_{k_\parallel, n+1}(&H_{01}^{n, n+1}(t))^\dagger\Psi_{k_\parallel, n}, \Psi_{\mathbf{k}_\parallel, n}^\dagger\Psi_{\mathbf{k}_\parallel, n}] = \Psi^\dagger_{k_\parallel, n+1}(H_{01}^{n, n+1}(t))^\dagger\Psi_{k_\parallel, n}
    \end{split}
\end{equation}
\begin{equation}
    \begin{split}
        [\Psi^\dagger_{k_\parallel, n-1}(&H_{01}^{n-1, n}(t))\Psi_{k_\parallel, n}, \Psi_{\mathbf{k}_\parallel, n}^\dagger\Psi_{\mathbf{k}_\parallel, n}] = \Psi^\dagger_{k_\parallel, n-1}(H_{01}^{n-1, n}(t))\Psi_{k_\parallel, n}
    \end{split}
\end{equation}
\begin{equation}
    \begin{split}
        [\Psi^\dagger_{k_\parallel, n}(&H_{01}^{n-1, n}(t))^\dagger\Psi_{k_\parallel, n-1}, \Psi_{\mathbf{k}_\parallel, n}^\dagger\Psi_{\mathbf{k}_\parallel, n}] = -\Psi^\dagger_{k_\parallel, n}(H_{01}^{n-1, n}(t))^\dagger\Psi_{k_\parallel, n-1} \\
    \end{split}
\end{equation}
Now, addressing the in-plane commutator we have:
\begin{equation}
    \begin{split}
        &[ \Psi^\dagger_{k_\parallel, n}\mathcal{H}^n_{\text{MF}}(\mathbf{k}_\parallel - A_\parallel(t))\Psi_{k_\parallel,n}, \Psi_{\mathbf{k}_\parallel, n}^\dagger\Psi_{\mathbf{k}_\parallel, n}] = \sum_{i,j}\big(\mathcal{H}^n_{\text{MF}}(\mathbf{k}_\parallel - A_\parallel(t))\big)_{ij}[\psi^\dagger_{k_\parallel, n,i}\psi_{k_\parallel, n,j}, \psi_{\mathbf{k}_\parallel, n}^\dagger\psi_{\mathbf{k}_\parallel, n}]\\
        &= \sum_{i,j}\big(\mathcal{H}^n_{\text{MF}}(\mathbf{k}_\parallel - A_\parallel(t))\big)_{ij}\big(\delta_{(\mathbf{k}_\parallel, n, j)(\mathbf{k}_\parallel, n)}\psi^\dagger_{k_\parallel, n,i}\psi_{k_\parallel, n} - \delta_{(\mathbf{k}_\parallel, n, i)(\mathbf{k}_\parallel, n)}\psi_{\mathbf{k}_\parallel, n}^\dagger\psi_{\mathbf{k}_\parallel, n, j}\big)\\
        &= (\delta_{(\mathbf{k}_\parallel, n)(\mathbf{k}_\parallel, n)} - \delta_{(\mathbf{k}_\parallel, n)(\mathbf{k}_\parallel, n)})\Psi^\dagger_{k_\parallel, n}\mathcal{H}^n_{\text{MF}}(\mathbf{k}_\parallel - A_\parallel(t))\Psi_{k_\parallel,n} = 0
    \end{split}
    \label{in-plane arguement}
\end{equation}
Putting it all together we have:
\begin{equation}
    \begin{split}
        \frac{d \hat{N}_{\mathbf{k}_\parallel, n}}{dt} &= \frac{i}{\hbar} \bigg( [(\Psi^\dagger_{k_\parallel, n}(H_{01}^{n, n+1}(t))\Psi_{k_\parallel, n+1} + H.C. ), \Psi_{\mathbf{k}_\parallel, n}^\dagger\Psi_{\mathbf{k}_\parallel, n}] \\
        &+ [(\Psi^\dagger_{k_\parallel, n-1}(H_{01}^{n-1, n}(t))\Psi_{k_\parallel, n} + H.C. ), \Psi_{\mathbf{k}_\parallel, n}^\dagger\Psi_{\mathbf{k}_\parallel, n}] \bigg) \\
        &= \frac{i}{\hbar} \bigg( -\Psi^\dagger_{k_\parallel, n}(H_{01}^{n, n+1}(t))\Psi_{k_\parallel, n+1} + \Psi^\dagger_{k_\parallel, n+1}(H_{01}^{n, n+1}(t))^\dagger\Psi_{k_\parallel, n} \\
        &+ \Psi^\dagger_{k_\parallel, n-1}(H_{01}^{n-1, n}(t))\Psi_{k_\parallel, n} - \Psi^\dagger_{k_\parallel, n}(H_{01}^{n-1, n}(t))^\dagger\Psi_{k_\parallel, n-1} \bigg)\\
        &= -\frac{i}{\hbar}\bigg[(\Psi^\dagger_{k_\parallel, n}(H_{01}^{n, n+1}(t))\Psi_{k_\parallel, n+1} - H.C.) - (\Psi^\dagger_{k_\parallel, n-1}(H_{01}^{n-1, n}(t))\Psi_{k_\parallel, n} - H.C.) \bigg]\\
        &= -(\mathbf{\hat{j}}_{\mathbf{k}_\parallel, n\rightarrow n+1} - \mathbf{\hat{j}}_{\mathbf{k}_\parallel, n-1\rightarrow n})
    \end{split}
\end{equation}
\end{widetext}
Where:
\begin{equation}
    \begin{split}
        \mathbf{\hat{j}}_{\mathbf{k}_\parallel, n\rightarrow n+1} &=\frac{i}{\hbar}(\Psi^\dagger_{k_\parallel, n}(e^{-iA_z(t)}H_{01}^{n, n+1})\Psi_{k_\parallel, n+1} - H.C.)\\
        \mathbf{\hat{j}}_{\mathbf{k}_\parallel, n-1\rightarrow n} &=\frac{i}{\hbar}(\Psi^\dagger_{k_\parallel, n-1}(e^{-iA_z(t)}H_{01}^{n-1, n})\Psi_{k_\parallel, n} - H.C.)
    \end{split}
\end{equation}
Applying the continuity equation we then have:
\begin{equation}
    \begin{split}
        &\frac{d \hat{N}_{\mathbf{k}_\parallel, n}}{dt} = -(\mathbf{\hat{j}}_{\mathbf{k}_\parallel, n\rightarrow n+1} - \mathbf{\hat{j}}_{\mathbf{k}_\parallel, n-1\rightarrow n}) = -\mathbf{div}(\mathbf{\hat{j}}_{\mathbf{k}_\parallel, n})\\
        &\rightarrow \mathbf{div}(\mathbf{\hat{j}}_{\mathbf{k}_\parallel, n}) = (\mathbf{\hat{j}}_{\mathbf{k}_\parallel, n\rightarrow n+1} - \mathbf{\hat{j}}_{\mathbf{k}_\parallel, n-1\rightarrow n})
    \end{split}
\end{equation}
From here we are able to identify our inter-plane number current operator:
\begin{equation}
    \mathbf{\hat{j}}_{\mathbf{k}_\parallel, z} = \sum_{n=1}^{N_z-1}\mathbf{\hat{j}}_{\mathbf{k}_\parallel, n\rightarrow n+1}
\end{equation}
\begin{equation}
    \mathbf{\hat{j}}_{z} = \sum_{\mathbf{k}_\parallel}\sum_{n=1}^{N_z-1}\mathbf{\hat{j}}_{\mathbf{k}_\parallel, n\rightarrow n+1}
\end{equation}
Note: $\mathbf{\hat{j}}_{\mathbf{k}_\parallel, 0\rightarrow 1} = \mathbf{\hat{j}}_{\mathbf{k}_\parallel, N_z\rightarrow N_z+1} = 0$ since there are no $n=0$ or $n=N_z+1$ layers for a bond current to exist in. \\
Lastly we scale the inter-plane number current to obtain our inter-plane current operator. Finally we have derived both of our in-plane and inter-plane current operators, $\mathbf{\hat{J}}_{\alpha}$ and $\mathbf{\hat{J}}_{z}$:
\begin{equation}
    \mathbf{\hat{J}}_{\alpha} = e\sum_{\mathbf{k}_\parallel}\sum_{n=1}^{N_z}\Psi^\dagger_{k_\parallel, n}\frac{1}{\hbar}\left[\frac{d\mathcal{H}^n_{\text{MF}}}{d\mathbf{k}_\alpha}\right]_{\mathbf{k}_\parallel - A_\parallel(t)}\Psi_{k_\parallel,n}
    \label{current_original1}
\end{equation}
(where $\alpha = x,y$),
\begin{equation}
    \begin{split}
            &\mathbf{\hat{J}}_{z} = e \mathbf{\hat{j}}_z \\
            &=  e\sum_{\mathbf{k}_\parallel}\sum_{n=1}^{N_z-1}\frac{i}{\hbar}(\Psi^\dagger_{k_\parallel, n}(e^{-iA_z(t)}H_{01}^{n, n+1})\Psi_{k_\parallel, n+1} - H.C.)
    \label{current_original2}
    \end{split}
\end{equation}
Note: The numerical implementation of this section uses the number currents directly as our observables are insensitive to the overall constant.
\subsection{Deriving $-\frac{\partial H(k,t)}{\partial A_\alpha}$ and the current operator}
We additionally provide a second derivation of the same current operators by an algebraically independent method using the vector potential derivative form, $-\frac{\partial H(k,t)}{\partial A_\alpha}$. 
\begin{widetext}
\begin{equation}
    \begin{split}
        &-\frac{\partial H(k,t)}{\partial A_\alpha} = -\frac{\partial}{\partial A_\alpha}\left[ \sum_{n=1}^{N_z-1} (\Psi^\dagger_{k_\parallel, n}(e^{-iA_z(t)}H_{01}^{n, n+1})\Psi_{k_\parallel, n+1} + H.C. )
       + \sum_{n=1}^{N_z} \Psi^\dagger_{k_\parallel, n}\mathcal{H}^n_{\text{MF}}(\mathbf{k}_\parallel - A_\parallel(t))\Psi_{k_\parallel,n}
        \right] \\[10pt]
        &= -\sum_{n=1}^{N_z-1} (\Psi^\dagger_{k_\parallel, n}(-i\delta_{\alpha z})(e^{-iA_z(t)}H_{01}^{n, n+1})\Psi_{k_\parallel, n+1} + H.C. )
           - \sum_{n=1}^{N_z} \Psi^\dagger_{k_\parallel, n}\frac{\partial}{\partial A_\alpha}[\mathcal{H}^n_{\text{MF}}(\mathbf{k}_\parallel - A_\parallel(t))]\Psi_{k_\parallel,n} \\[10pt]
        &\rightarrow \frac{\partial}{\partial A_\alpha}[\mathcal{H}^n_{\text{MF}}(\mathbf{k}_\parallel - A_\parallel(t))] = \frac{\partial [\mathcal{H}^n_{\text{MF}}(\mathbf{k}_\parallel - A_\parallel(t))]}{\partial (\mathbf{k}_\parallel - A_\parallel(t))}\frac{\partial (\mathbf{k}_\parallel - A_\parallel(t))}{\partial A_\alpha} = \frac{\partial [\mathcal{H}^n_{\text{MF}}(\mathbf{k}_\parallel - A_\parallel(t))]}{\partial (\mathbf{k}_\parallel - A_\parallel(t))}(-\delta_{(x,y), \alpha}) \\[10pt]
        &\rightarrow -\sum_{n=1}^{N_z-1} (\Psi^\dagger_{k_\parallel, n}(-i\delta_{\alpha z})(e^{-iA_z(t)}H_{01}^{n, n+1})\Psi_{k_\parallel, n+1} + H.C. )
           - \sum_{n=1}^{N_z} \Psi^\dagger_{k_\parallel, n}\left[\frac{\partial [\mathcal{H}^n_{\text{MF}}(\mathbf{k}_\parallel - A_\parallel(t))]}{\partial (\mathbf{k}_\parallel - A_\parallel(t))}(-\delta_{(x,y), \alpha})\right]\Psi_{k_\parallel,n} \\[10pt]
    \end{split}
\end{equation}
Let us first examine the $\alpha=z$ case:
\begin{equation}
   \begin{split}
        &\rightarrow -\sum_{n=1}^{N_z-1} (\Psi^\dagger_{k_\parallel, n}(-i)(e^{-iA_z(t)}H_{01}^{n, n+1})\Psi_{k_\parallel, n+1} + H.C. )
           - \sum_{n=1}^{N_z} \Psi^\dagger_{k_\parallel, n}\left[\frac{\partial [\mathcal{H}^n_{\text{MF}}(\mathbf{k}_\parallel - A_\parallel(t))]}{\partial (\mathbf{k}_\parallel - A_\parallel(t))}(-0)\right]\Psi_{k_\parallel,n} \\[10pt]
        &= -\sum_{n=1}^{N_z-1} (\Psi^\dagger_{k_\parallel, n}(-ie^{-iA_z(t)})(H_{01}^{n, n+1})\Psi_{k_\parallel, n+1} +  \Psi^\dagger_{k_\parallel, n+1}(ie^{iA_z(t)})([H_{01}^{n, n+1}]^\dagger)\Psi_{k_\parallel, n}) \\[10pt]
        &\rightarrow J_z = \sum_{n=1}^{N_z-1} i(\Psi^\dagger_{k_\parallel, n}(e^{-iA_z(t)}H_{01}^{n, n+1})\Psi_{k_\parallel, n+1} -  H.C.)
   \end{split}
\end{equation}
\begin{table*}[t]
\caption{\label{tab:valid}\centering\endgraf Numerical and physical validation. Maxima run over layers $n$, times $t$, and the runs indicated.\endgraf $c_n(t) = n_{f,n}(t) + b_n^2(t) - 1$. ``$\Delta t$ halving'' pairs differ in $\Delta t$ by a factor of 2.0--2.2.}
\begin{ruledtabular}
\renewcommand{\arraystretch}{1.2}
\begin{tabular}{l l l}
Check & Quantity & \multicolumn{1}{c}{Result} \\
\colrule
\multicolumn{3}{l}{\textit{Initial State}} \\
$b_n$ Stationarity      & max$|\operatorname{Im}{(\Phi_n(t_0))}|$     &    $\le 5.6\times 10^{-17}$ (over 119 tested runs)  \\
Local Constraint at $t_0$ & max$|n_{f,n} + b_n^2 -1|$     & $\le 2.4\times 10^{-8}$ at every Nz      \\
$\lambda_n$ Grid-Shift Rebase  & max$|\lambda_n(t_0) - \lambda_n^{\text{(static solve)}}|$   & $\le 3.1 \times 10^{-8}$  (across all systems)   \\
Field-Free Propagation   & max$|b_n(t)-b_n(t_0)|$         & $\sim 1.1\times 10^{-8}$ at $\Delta t=0.025$ \\[6pt]
\multicolumn{3}{l}{\textit{Integrator}}              \\
Local Constraint Drift (LCD) & $\text{max}_{n,t}|c_n(t) - c_n(t_0)|$; $c_n(t) = n_{f,n}(t) + b_n^2(t) -1$  & $< 1\times 10^{-4}$ across all runs, enforced  \\
$2^{\text{nd}}$ Order LCD Scaling with $\Delta t$   &  LCD Ratio vs $(\Delta t \text{ Ratio})^2$ & $<3\%$ Diff. in all Comparisons       \\[6pt]
\multicolumn{3}{l}{\textit{Convergence of Ratio, $r_n$}}              \\
$r_n$ stability under $\Delta t$ halving  & $\text{max}|r_n^{(\Delta t)} - r_n^{(\Delta t/2)}|$  & $\le 2.3\times 10^{-2}$ \\
$r_n$ stability across $n_{k,\text{2D}}$ $(30\rightarrow40)$   & $|r_1^{(n_{k,\text{2D}}=30)} - r_1^{(n_{k,\text{2D}}=40)}|$  &  $\le 3\times 10^{-3}$ on tested runs    \\
$r_n$ stability across thicknesses      & $\Delta r_n^{(Nz, Nz')} =\text{max}|r_n^{(Nz)} - r_n^{(Nz')}|$   & $\Delta r_n^{(64,112)} = 0.01$ \\[6pt]  
\multicolumn{3}{l}{\textit{Symmetry and Consistency}}              \\
Profile stability across $n_{k,\text{2D}}$ $(30\rightarrow40)$    & $\Delta b_n^{(30, 40)} =\text{max}|b_n^{(n_{k,\text{2D}}=30)} - b_n^{(n_{k,\text{2D}}'=40)}|$ & $\le 6.5\times 10^{-6}$      \\
Mirror Symmetry across Layers      & $|r_1 - r_{N_z}|$  & $\le 1\times 10^{-12}$ for all runs  \\
Helical Symmetry                   & $r_n^{(LCP)} - r_n^{(RCP)}$  & $\le 1\times 10^{-13}$; $J_x$ equal, $J_y$ reversed       \\
Exact vs. Fast Solver Methods     &  $\text{max}|b_n^{(\text{exact})}(t)-b_n^{(\text{fast})}(t)|$ & $\le 2.9\times 10^{-8}$ across control runs       \\
Radial Gauge Constraint     &  $b_n$ value & $b_n(t) > 0$ for all runs, enforced      \\
Orthonormality Spot Check     &  $\langle\psi_s|\psi_s\rangle$ (random $s$)  & $\le 3.2\times 10^{-13}$ across every check        \\
\end{tabular}
\end{ruledtabular}
\end{table*}
Then examining the remaining directions:
\begin{equation}
    \begin{split}
        &\rightarrow -\sum_{n=1}^{N_z-1} (\Psi^\dagger_{k_\parallel, n}(-0)(e^{-iA_z(t)}H_{01}^{n, n+1})\Psi_{k_\parallel, n+1} + H.C. )
           - \sum_{n=1}^{N_z} \Psi^\dagger_{k_\parallel, n}\left[\frac{\partial [\mathcal{H}^n_{\text{MF}}(\mathbf{k}_\parallel - A_\parallel(t))]}{\partial (\mathbf{k}_\parallel - A_\parallel(t))}(-\delta_{(x,y), \alpha})\right]\Psi_{k_\parallel,n} \\[10pt]
           &= -\sum_{n=1}^{N_z} \Psi^\dagger_{k_\parallel, n}\left[\frac{\partial [\mathcal{H}^n_{\text{MF}}(\mathbf{k}_\parallel - A_\parallel(t))]}{\partial (\mathbf{k}_\parallel - A_\parallel(t))}(-\delta_{(x,y), \alpha})\right]\Psi_{k_\parallel,n} \\[10pt]
           &= -\sum_{n=1}^{N_z} \Psi^\dagger_{k_\parallel, n}\left[\frac{\partial [\mathcal{H}^n_{\text{MF}}(\mathbf{k}_\parallel - A_\parallel(t))]}{\partial (\mathbf{k}_\parallel )}\frac{\partial (\mathbf{k}_\parallel )}{\partial (\mathbf{k}_\parallel - A_\parallel(t))} (-\delta_{(x,y), \alpha})\right]\Psi_{k_\parallel,n} \\[10pt] 
           &\text{By chain rule: } \frac{\partial (\mathbf{k}_\parallel - A_\parallel(t))}{\partial (\mathbf{k}_\parallel )} = \frac{\partial (\mathbf{k}_\parallel)}{\partial (\mathbf{k}_\parallel )} - \frac{\partial (A_\parallel(t))}{\partial (\mathbf{k}_\parallel )} = 1 - 0 = 1 \quad \text{($A_\parallel(t)$ has no $\mathbf{k}_\parallel$ dependence)}\\[10pt]
           &\text{Thus:}\rightarrow \frac{\partial (\mathbf{k}_\parallel )}{\partial (\mathbf{k}_\parallel - A_\parallel(t))} = \frac{1}{\frac{\partial (\mathbf{k}_\parallel)}{\partial (\mathbf{k}_\parallel )} - \frac{\partial (A_\parallel(t))}{\partial (\mathbf{k}_\parallel )}} = \frac{1}{1-0} = 1 \quad \text{(At fixed $A_\parallel(t)$)}
    \end{split}
\end{equation}
\end{widetext}

This leaves us with the current operator expressions:
\begin{equation}
    \begin{split}
    \mathbf{\hat{J}}_\alpha &=  \sum_{n=1}^{N_z} \Psi^\dagger_{k_\parallel, n}\left[\frac{\partial [\mathcal{H}^n_{\text{MF}}(\mathbf{k}_\parallel - A_\parallel(t))]}{\partial (\mathbf{k}_\alpha )} \right]\Psi_{k_\parallel,n} \\[10pt]
    \end{split}
\end{equation}
\begin{equation}
    \begin{split}
    \mathbf{\hat{J}}_{z} &= \sum_{n=1}^{N_z-1} i(\Psi^\dagger_{k_\parallel, n}(e^{-iA_z(t)}H_{01}^{n, n+1})\Psi_{k_\parallel, n+1} -  H.C.)
    \end{split}
    \label{current}
\end{equation}
exactly matching our previously derived expressions in \eqref{current_original1} and \eqref{current_original2}.
\section{Validation table}\label{subsection: validation table}
Table.\ref{tab:valid} is the assembly of physical and numerical validations performed in order to ensure confidence in the results of our computational pipeline. Contained within are four sections that cover the validation of the system's initialization at $t_0$ and field-free propagation, the numerical accuracy of the integrator, the convergence of observable $r_n$, and the expected symmetries and consistencies. 
The local constraint drift measured in Table~\ref{tab:valid} is of unique importance as it isolates the error from any mismatch between the Heun update of $b_n$ and the fermionic propagation. This is due to the propagator being unitary by construction, meaning any drift is unable to come from a loss of norm. As such, every computed meltdown profile passes the local constraint drift check that limits any drift to $<1\times 10^{-4}$ and maintains auxiliary-boson amplitude $> 0$ at all times. Notably, the timestep, $\Delta t$, can additionally be decreased to rescue a drift that exceeds the $<1\times 10^{-4}$ threshold, but should the decrease in $\Delta t$ be insufficient and the threshold still be exceeded, then the data is excluded.
\begin{figure}
    \centering
    \includegraphics[width=0.99\columnwidth]{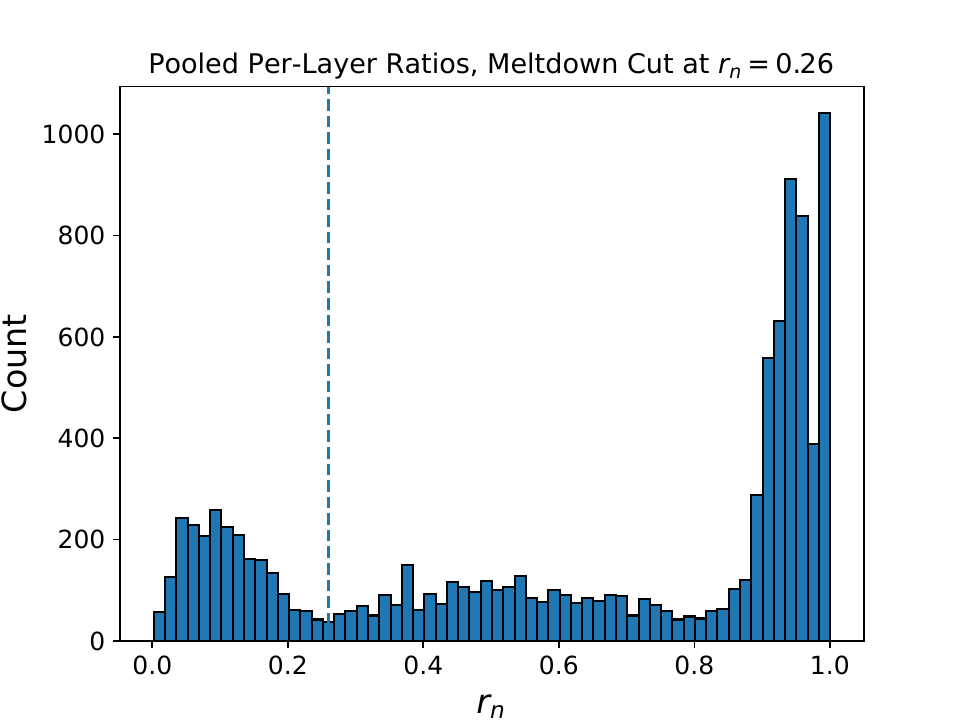}\par
    \caption{Histogram of Per-Layer Ratios, $r_n$. The distribution reveals strong clusters near $1.0$ where the slab layers are unmelted and around $0.1$ where the layers have had their Kondo screening melted by the laser pulse. A cut is taken at the local minimum beyond the melted layers mode to serve as the Kondo screening meltdown threshold, $r_n^{(\text{Melt})}$ }
    \label{fig:Plateau Histogram}
\end{figure}
\begin{figure}
    \centering

    \makebox[1.5em][l]{(a)}\label{Fig:Parameter Scan:(a)}%
    \includegraphics[width=0.94\columnwidth]{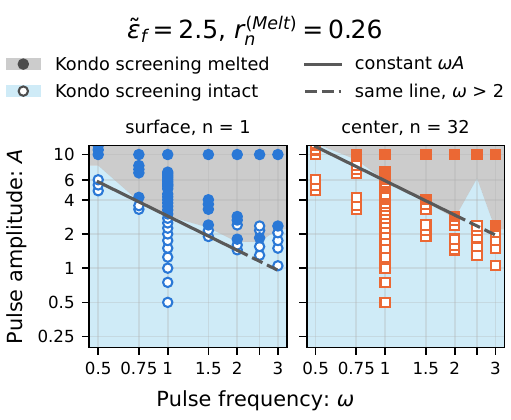}\par
    \medskip
    \makebox[1.5em][l]{(b)}\label{Fig:Parameter Scan:(b)}%
    \includegraphics[width=0.94\columnwidth]{Parameter_Scan/A_p_vs_omega_-_epf2500000_-_Nz64_-_nk2d40_-_cut032.pdf}

    \caption{Pulse Amplitude, $A$, vs Pulse Frequency, $\omega$ parameter scan for the trivial KI ($\tilde\epsilon_f =2.50000$) examining the surface layers (Left) and center layers (Right). In each figure the solid-to-dashed line is constant peak field ($\omega A$) and the filled points represent runs in which the meltdown threshold, (a) $r_n^{(\text{Melt})} = 0.26$ and (b) $r_n^{(Melt)} = 0.32$, has been reached. In (a) there exists an inconsistency in which runs are labeled unmelted despite a lower pulse amplitude run being labeled melted at the same frequency. This inconsistency is resolved in (b) by a small shift of the meltdown threshold to account for the rise in the low plateau when additional layers melt.}
    \label{fig:Param Scan}
\end{figure}
\section{Initial meltdown threshold from pooled per-layer ratios}\label{Appendix: per-layer ratios}
Pooling the per-layer ratios, $r_n$, across $156$ runs ($76$ trivial $\tilde\epsilon_f =2.5$ and $80$ strong $\tilde\epsilon_f =1.1208$) we show a histogram (Fig~\ref{fig:Plateau Histogram}) and observe their distribution. Examining Fig.~\ref{fig:Plateau Histogram}, there are strong clusters centered near $0.9$ and $0.1$. We interpret these clusters as the signals of the layers in an intact Kondo screening state and a melted Kondo screening state, respectively. We then establish an initial meltdown threshold by taking a cut at the local minimum to the right of the melted screening cluster. This cut gives an initial meltdown threshold of $r_n^{(\text{Melt})} = 0.26$. 
\begin{table*}
\caption{\label{tab:fitting functions} Fitting Functions and bounds: All fits computed using scipy.optimize's "curve fit" function.}
\begin{ruledtabular}
\begin{tabular}{l l}
Fitting Function & Bounds \\
\colrule
Exponential Fit : $f(x) = a - \exp{\big(b(x-c)\big)}$   & $[a:0.5$--$1.5, b:0.005$--$1, c:0.9x_{max}$--$1.1x_{max}]$   \\[4pt]
Polynomial Fit : $f(x) = ax+bx^2+cx^3+dx^4+ex^5$  & No bounds specified \\[4pt]
Decreasing Logistic Fit : $f(x) = \frac{a}{1+\exp{\big((x-x_0)/k \big)}}$   & $[a:0.5$--$1.5, x_0:0.0$--$1.5x_{max}, k:0.001x_{span}$--$2x_{span}]$    \\[4pt]
\end{tabular}
\end{ruledtabular}
\end{table*}
Fig.~\ref{fig:Param Scan} shows a parameter scan across values of pulse amplitude ($A$) and pulse frequency ($\omega$) for the surface layers (left) and center layers (right). We take the initial meltdown threshold to determine the meltdown status of each run in the parameter scan (Fig.~\ref{fig:Param Scan}a), where filled (unfilled) the points correspond to layer ratios that are below (above) the meltdown threshold. The rise in $b_n$ observed in Fig.~\ref{fig:Surface Bump} that occurs once interior layers begin melting causes inconsistent meltdown readings in Fig.~\ref{fig:Param Scan}a where, at fixed omega points with a higher amplitude than a melted point are determined as unmelted. As such, the meltdown threshold is shifted from $r_n^{(\text{Melt})}=0.26$ to $0.32$ in order to account for the interior-melting associated bump in $b_n$. Performing the parameter scan again with the shifted threshold (Fig~\ref{fig:Param Scan}b)produces a more consistent result. 
\section{Fitting functions and bounds}
Table.~\ref{tab:fitting functions} contains the fitting functions and bounds used with scipy.optimize's "curve\_fit" function in Fig.~\ref{fig:Energetics Fitted} to fit each dataset and calculate the residuals to compare the root mean squares.
\newpage
\bibliography{references}
\end{document}